\documentclass[aps,prd,10pt,twocolumn,preprintnumbers,superscriptaddress,bibnotes,nofootinbib,letterpaper,longbibliography]{revtex4-2}

\usepackage{hyperref}
\usepackage{graphicx}
\usepackage{amsfonts,amsmath,amssymb,bm}
\usepackage{physics}
\usepackage{svg}
\usepackage{array}
\usepackage[normalem]{ulem}
\usepackage[table]{xcolor}
\usepackage{float}

\hypersetup{
  colorlinks  = true,
  urlcolor    = blue,
  linkcolor   = blue,
  citecolor   = red
}

\newcommand{\orcid}[1]
{\begingroup
  \hypersetup{hidelinks}\href{https://orcid.org/#1}{\includegraphics[width=9pt]{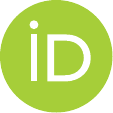}
} \endgroup}

\begin{document}

\title{Towards a new probe of solar coronal fields via the daily cosmic-ray shadow}

\author{Dylan M. H. Leung \orcid{0009-0007-5539-2151}}
\email{leung.253@osu.edu}
\affiliation{Center for Cosmology and AstroParticle Physics (CCAPP), \href{https://ror.org/00rs6vg23}{The Ohio State University}, Columbus, OH 43210, USA}
\affiliation{Department of Physics, \href{https://ror.org/00rs6vg23}{The Ohio State University}, Columbus, OH 43210, USA}

\author{John F. Beacom \orcid{0000-0002-0005-2631}}
\email{beacom.7@osu.edu}
\affiliation{Center for Cosmology and AstroParticle Physics (CCAPP), \href{https://ror.org/00rs6vg23}{The Ohio State University}, Columbus, OH 43210, USA}
\affiliation{Department of Physics, \href{https://ror.org/00rs6vg23}{The Ohio State University}, Columbus, OH 43210, USA}
\affiliation{Department of Astronomy, \href{https://ror.org/00rs6vg23}{The Ohio State University}, Columbus, OH 43210, USA} 

\author{Jung-Tsung Li \orcid{0000-0003-1671-3171}}
\email{li.12638@osu.edu}
\affiliation{Center for Cosmology and AstroParticle Physics (CCAPP), \href{https://ror.org/00rs6vg23}{The Ohio State University}, Columbus, OH 43210, USA}
\affiliation{Department of Physics, \href{https://ror.org/00rs6vg23}{The Ohio State University}, Columbus, OH 43210, USA}
\affiliation{Department of Astronomy, \href{https://ror.org/00rs6vg23}{The Ohio State University}, Columbus, OH 43210, USA} 

\author{Annika H. G. Peter \orcid{0000-0002-8040-6785}}
\email{peter.33@osu.edu}
\affiliation{Center for Cosmology and AstroParticle Physics (CCAPP), \href{https://ror.org/00rs6vg23}{The Ohio State University}, Columbus, OH 43210, USA}
\affiliation{Department of Physics, \href{https://ror.org/00rs6vg23}{The Ohio State University}, Columbus, OH 43210, USA}
\affiliation{Department of Astronomy, \href{https://ror.org/00rs6vg23}{The Ohio State University}, Columbus, OH 43210, USA} 

\date{\today}

\begin{abstract}
Solar coronal magnetic fields, which shape the magnetic environment of the solar system, are not adequately understood.  These fields also shape the solar cosmic-ray shadow, a deficit of Galactic cosmic rays caused by physical absorption and magnetic deflection. We develop the first detailed theoretical framework to predict the daily time dependence of the solar shadow, especially its morphology, which is irregular when not averaged over long time periods. Through a series of cosmic-ray backtracing simulations of increasing complexity, we show how different coronal magnetic structures affect the shadow morphology.  We also show that these effects occur primarily within a narrow radial zone of the low corona, approximately 1.05--1.35$R_\odot$ for 1--100 TeV cosmic rays, with low-coronal loops playing an important role. Building on this, we develop a fast analytical forward calculation that adequately approximates our full calculation.  Overall, our results show that the solar shadow could be a powerful new probe of coronal magnetic fields.  Excitingly, the Large High Altitude Air Shower Observatory (LHAASO) has demonstrated the statistics needed to measure the daily solar shadow, though it does not yet have the angular resolution.  A detector upgrade to better resolve Galactic gamma-ray sources would also have a high payoff in understanding solar coronal fields.
\end{abstract}

\maketitle


\section{Introduction}

The Sun provides a unique laboratory for studying astrophysical magnetic fields in great detail, a crucial benchmark for understanding other stars~\cite{2000CAS....34.....S, 2006RPPh...69..563S, 2012LRSP....9....6M, 2012LRSP....9....1R}.  We focus here on the solar coronal fields --- essential for understanding coronal heating, cosmic-ray propagation, and space weather --- for which there are key unknowns~\cite{Klimchuk:2005nx, 2013LRSP...10....3P, 2013LRSP...10....5O, 2014A&ARv..22...78W, 2021LRSP...18....4T}.  Currently, the 3D topology of the fields in the low corona (approximately $1$–$3R_\odot$ from the solar center) must be inferred from measurements at the photospheric surface via, e.g., the Zeeman splitting technique with the Solar Dynamics Observatory (SDO)~\cite{2012SoPh..275..207S, 2012SoPh..275..229S, 2014SoPh..289.3483H} and the Daniel K. Inouye Solar Telescope (DKIST)~\cite{2020SoPh..295..172R, 2021SoPh..296...70R, 2024SciA...10.1604S}. These surface-field measurements are then extrapolated outward from the photosphere into the corona using models such as the Potential Field Source Surface (PFSS) approximation~\cite{1969SoPh....9..131A} or more advanced magnetohydrodynamic (MHD) simulations~\cite{1999PhPl....6.2217M, 1999JGR...104.9809L,2001JGR...10615889R, 2006ApJ...653.1510R}.  

The 3D coronal fields also shape the formation of the 2D solar cosmic-ray shadow, which is the deficit of Galactic cosmic-ray hadrons in the solar direction due to physical absorption and magnetic deflection.  Although the deficit is modest at energies 1--100~TeV, the statistical significance can be high due to the high exposure~\cite{PhysRev.108.450, 2006AdSpR..38..936A, Zhu:2011rgc, TibetASgamma:2013rjm, Enriquez-Rivera:2015kft, BeckerTjus:2019rqu, KM3NeT:2022pfm, IceCube:2020bsn, Cui:2023gco, 2024ApJ...966...67A, 2024Innov...500695., Xia:2026hxf}.  For example, measurements by the High-Altitude Water Cherenkov (HAWC) observatory achieve statistical significances of 15–59$\sigma$ for year-long exposures, despite shadow deficits of order 1\%~\cite{Enriquez-Rivera:2015kft}. Observations from multiple experiments have established several key results, including the anticorrelation between solar activity and the shadow deficit~\cite{2006AdSpR..38..936A, Zhu:2011rgc, Enriquez-Rivera:2015kft, 2019ApJ...872..133A, IceCube:2020bsn, 2022cosp...44.1561T}. But the underlying mechanism of how the coronal fields shape the solar shadow is poorly understood.

\begin{figure}[t!]
    \centering
    \includegraphics[width=0.95\columnwidth]{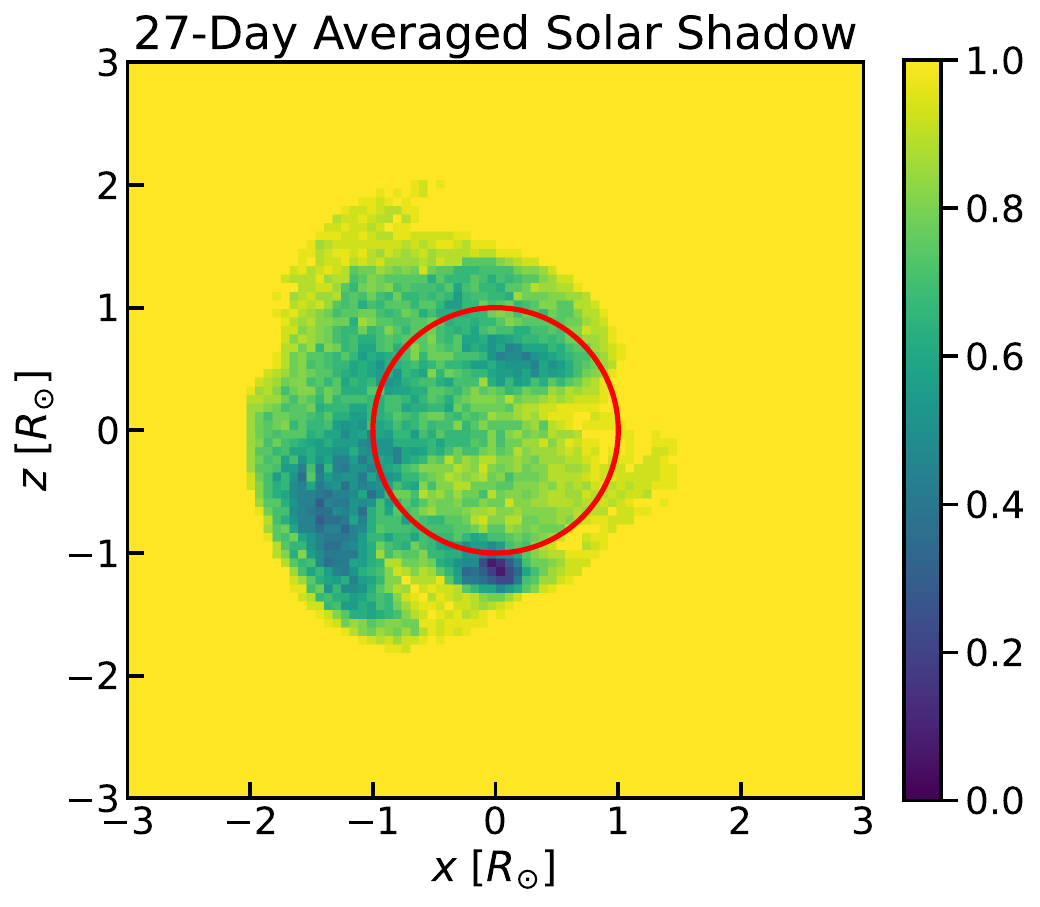}\\[1mm]
    \includegraphics[width=0.95\columnwidth]{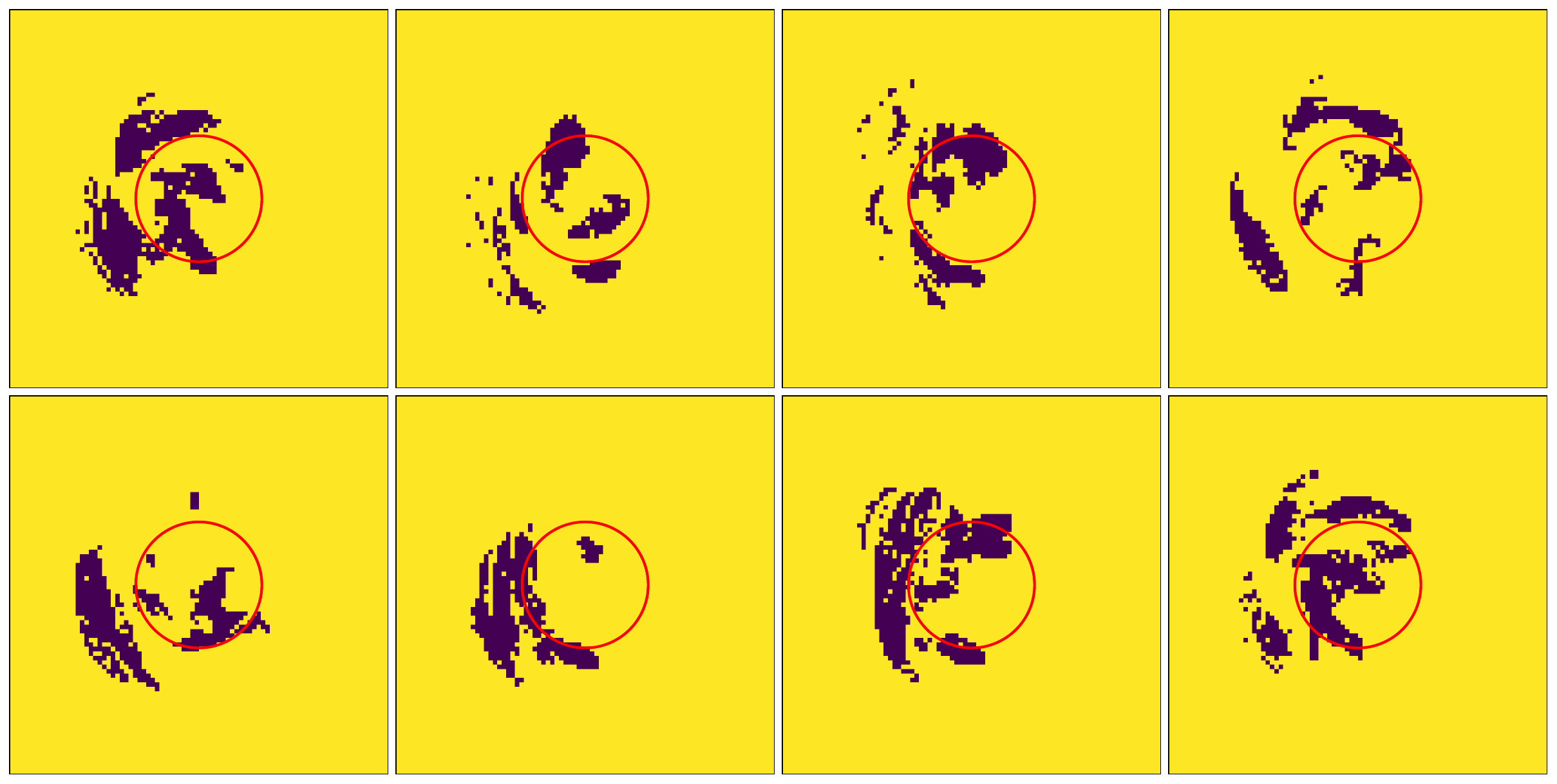}
    \caption{Simulated solar shadows for an ideal detector: 27-day average (\textbf{Top panel}; color bar showing the fraction of cosmic rays not blocked by the Sun) and example daily snapshots (\textbf{Bottom panel}; binary shadow positions). The red circle shows the solar size.  The daily snapshots embed rich new information about dynamical coronal field structures.}
    \label{fig:schematic_diagram}
\end{figure}

In this paper, we develop the first detailed theoretical framework to predict the daily time dependence of the solar shadow, \textit{which connects the 3D topology of the coronal magnetic fields to the 2D morphology of the shadow}. We do this by calculating the impact of different magnetic field configurations, starting from simple multipole models and ranging to more realistic coronal fields, where we use the existing PFSS model as an example. Rather than assuming that the PFSS model accurately reproduces the true coronal fields, we use it to generate representative magnetic-field configurations for which we can calculate the corresponding shadows, investigate the correlations between the fields and shadow morphology, and explore the potential for reconstructing the underlying fields.  In future work, we will explore the inverse problem in detail.

We focus on the daily shadow because the Large High Altitude Air Shower Observatory (LHAASO) has recently demonstrated that it has the exposure needed for this, though it does not yet have the necessary angular resolution (see Sec.~\ref{subSection:shadowreview}). For other experiments like HAWC, which has lower exposure but better angular resolution, it may be possible to obtain interesting results with moderately long time bins.

Figure~\ref{fig:schematic_diagram} previews the science prospects for measuring daily solar shadows for the example of 3-TeV cosmic rays and an idealized detector.  The shadow, averaged over a full solar rotation cycle of approximately 27 days (using the PFSS-derived field for Carrington rotation 2193~\cite{JSOClookdata}) produces a shadow that is approximately circular, from which only limited physical information can be extracted, such as its width, centroid offset, and total deficit.  Here the simulated shadow has a size of $\sim$0.5$^\circ$ radius due to the magnetic deflection of cosmic rays in the coronal fields, causing the shadow to exceed the geometric size of the Sun, which is 0.26$^\circ$ radius.  In contrast with the shape of the month-averaged shadow, the daily shadows, which show the binary shadow positions in a single backtracing simulation, show irregular morphologies that encode rich information about the coronal fields. 

While previous studies have primarily focused on the time-averaged properties of the solar shadow, the novelty of this work lies in exploring the detailed morphology of the daily 2D shadow and its connection to the underlying 3D coronal magnetic-field topology.

The rest of this paper is organized as follows. In Sec.~\ref{section:review}, we briefly review necessary material. In Sec.~\ref{section:simSetup}, we describe our simulation setup. In Sec.~\ref{section:moduleA} (Module A, the first of three of increasing complexity for the assumed magnetic fields), we calculate the solar shadow produced by simple multipole fields. In Sec.~\ref{section:moduleB} (Module B), we present empirical relationships governing the shadow formation process that allow us to analytically estimate the shadow shape given a magnetic field without relying on full particle simulations.  In Sec.~\ref{section:moduleC} (Module C), we present our results for the solar shadow produced by PFSS magnetic fields.  In Sec.~\ref{section:conclusions}, we discuss the relation between solar shadow formation and the local field structure, and the potential of using shadow as a probe of the low coronal fields.  In the Appendix, we provide some additional figures to help understand the main results.


\section{Review of Relevant Physics}
\label{section:review}

In this section, we review existing coronal magnetic field models and the relevant physics of the solar shadow. Understanding the capabilities and limitations of current coronal field models provides a useful context for exploring the solar shadow as a potential new probe of some local magnetic structures in the low coronal zone, where the field strength is expected to typically be in the range 1--10~G. Rather than replacing existing coronal field models, solar shadow observations could provide complementary constraints.


\subsection{Coronal Field Models}

Solar photospheric magnetic fields have been precisely measured through full-disk vector magnetograph, enabled by instruments such as the Vector SpectroMagnetograph (VSM) on the Synoptic Optical Longterm Investigations of the Sun (SOLIS)~\cite{Henney:2006us, 2003SPIE.4853..194K} and the Helioseismic and Magnetic Imager (HMI)~\cite{2012SoPh..275..207S}, on the Solar Dynamics Observatory (SDO) satellite.  These measurements use the Zeeman effect to infer the vector magnetic field at the solar surface.  However, in addition to observational uncertainties, there is a 180-degree ambiguity in the transverse-field direction~\cite{1994SoPh..155..235M, 2006SoPh..237..267M, 2009SoPh..260...83L}. 

Solar coronal magnetic fields must generally be extrapolated from photospheric fields, which is an imperfect process.  Among models for this extrapolation, the PFSS model~\cite{1969SoPh....6..442S, 1969SoPh....9..131A, 1992ApJ...392..310W} is one of the most widely used. It assumes a current-free corona and imposes a source surface, typically at $\sim$$2.5R_\odot$, where the magnetic fields become radial and connect to the interplanetary magnetic fields (IMFs).  Near this point, the fields are typically expected to be 0.01--0.2~G.  Owing to its simplicity and computational efficiency, PFSS has been extensively used to reconstruct the large-scale coronal magnetic fields and to study coronal topology, solar-wind source regions, and magnetic connectivity to the heliosphere~\cite{2011SoPh..269..367L,2017ApJ...835...63K, 2020ApJS..246...23B}.

However, the PFSS model has significant limitations.  Its current-free assumption neglects non-potential magnetic structures and dynamic processes in the corona. And its predictions can also depend on model choices such as the source-surface height and the input magnetograms.  Comparisons with heliospheric observations reveal discrepancies such as the underestimation of the open magnetic flux~\cite{2011SoPh..269..367L,2017ApJ...835...63K, 2020ApJS..246...23B, 2024ApJ...970..131S}. More advanced extrapolation approaches therefore incorporate additional coronal physics. These include the current sheet source surface (CSSS) model~\cite{1995JGR...100...19Z}, nonlinear force-free field (NLFFF) models~\cite{Wiegelmann:2008nj}, and the horizontal current--current sheet--source surface (HCCSSS) model~\cite{2016ApJ...823...21A}, which account for electric currents and current sheets to varying degrees. Global magnetohydrodynamic (MHD) simulations provide a self-consistent description by including plasma dynamics and non-potential effects, although at substantially greater computational cost~\cite{2006ApJ...653.1510R, 2009ApJ...690..902L}.

As a new development, observations with DKIST provide the first spatially resolved detections of the coronal Zeeman effect, enabling direct measurements of the coronal magnetic fields~\cite{2024SciA...10.1604S}. These observations are currently based on localized off-limb raster scans rather than full-disk measurements, and the inferred coronal magnetic fields remain limited by the optically thin nature of the coronal emission integrated along the line of sight.  Further, reconstructions of the coronal magnetic fields rely on assumptions about the complex plasma and magnetic environment.  But ultimately, DKIST measurements may be able to open a new field of routine Zeeman-based coronal magnetometry.  Regardless, complementary approaches are needed.


\subsection{Solar Shadow}
\label{subSection:shadowreview}

Some of the earliest detailed solar shadow observations were made by Tibet AS$\gamma$~\cite{2006AdSpR..38..936A, TibetASgamma:2013rjm} at cosmic-ray energies $\sim$10~TeV and ARGO-YBJ~\cite{Zhu:2011rgc} at $\sim$5~TeV.  Both experiments are ground-based air-shower experiments that detect secondary particles produced by cosmic-ray interactions in the Earth's atmosphere. Modeling studies by Tibet AS$\gamma$ demonstrated that the solar shadow can be influenced by solar coronal magnetic fields, the IMF, and coronal mass ejections (CMEs)~\cite{TibetASgamma:1993qfo, Amenomori:1994aop, Amenomori:2000cq, TibetASg:2018tso}. In particular, these papers showed that the east--west displacement is mainly governed by the combined effects of the solar dipole field and the geomagnetic field, while the north--south displacement is primarily controlled by the IMF~\cite{Amenomori:2000cq}. The inclusion of data during CME transit periods has shown CMEs lead to a shallower central shadow deficit, particularly during solar maximum~\cite{TibetASg:2018tso}.

Other air-shower experiments, including Milagro~\cite{2003ICRC....7.4065X} (cosmic rays of $\sim$1~TeV), HAWC~\cite{Enriquez-Rivera:2015kft} (cosmic rays of $\sim$2--50~TeV), IceCube~\cite{IceCube:2020bsn} (reported results at median cosmic-ray energies of $\sim$40 and $\sim$100~TeV), KM3NeT~\cite{KM3NeT:2022pfm} (cosmic rays of 3--330~TeV), ANTARES~\cite{ANTARES:2020yqn} (atmospheric muons of $\sim$500~GeV), and LHAASO~\cite{Cui:2023gco, 2024Innov...500695.} (cosmic rays of $\sim$4 and $\sim$40~TeV), have observed the solar shadow and investigated its evolution throughout the solar cycle, commonly characterized by the sunspot number. These experiments consistently find a deeper shadow during solar minimum and a shallower shadow during solar maximum. This is because the more chaotic and irregular magnetic field during solar maximum tends to wash out the shadow.  Very recently, the Pierre Auger Observatory~\cite{Simkova:2025nlj} detected the solar shadow at much higher energies, with cosmic rays of $\sim$700~PeV, for which only geometric effects are relevant.

Some papers have tested coronal fields using the solar shadow. Analyses using 11 years of Tibet AS$\gamma$ data combined with numerical simulations showed that the observed variation of the solar shadow is better reproduced by the CSSS model than by the conventional PFSS model~\cite{TibetASgamma:2013rjm}. More recently, HAWC observations revealed a positive correlation between the shadow deficit and the low-latitude photospheric magnetic field, and an anticorrelation with the high-latitude field, with the deepest shadow occurring near solar minimum~\cite{2024ApJ...966...67A}. The study identified the $\sim$12--35~TeV cosmic-ray range as the most sensitive for probing the low coronal magnetic fields.

Nonetheless, nearly all previous studies have focused on the time- and direction-integrated properties of the solar shadow, such as the shadow width, centroid offset, and total deficit.  Despite a brief discussion about the fragmentation and spreading of the shadow in one previous work~\cite{BeckerTjus:2019rqu}, there is a lack of theoretical and observational work on the detailed morphology of the shadow. This is mainly due to the long integration times required to accumulate sufficient statistics for constructing solar shadow maps, often on the order of one year. Such long-term averaging washes out the imprint of coronal magnetic fields on the shadow morphology. Even the 2024 HAWC analysis~\cite{2024ApJ...966...67A} still averages over entire Carrington rotations of 27~days, thereby smoothing out local and short-timescale magnetic structures. 

LHAASO is a next-generation ground-based cosmic-ray and gamma-ray observatory located in Sichuan, China~\cite{LHAASO:2019qtb, LHAASO:2019qwt, 2021ChPhC..45h5002A, 2021Natur.594...33C, LHAASO:2024knt, LHAASO:2024kbg}. It detects extensive air showers produced when primary particles interact with Earth’s atmosphere. Its huge effective area and high event statistics enable observations of the solar shadow over a wide range of cosmic-ray energies and on short timescales.   Recently, using data collected in 2021, LHAASO reported the first successful measurements of the solar shadow on daily timescales~\cite{2024Innov...500695.}.  At a median cosmic-ray energy of $\sim$40 TeV, close to the optimal energy range (12--35 TeV) for probing the low coronal magnetic field suggested by HAWC~\cite{2024ApJ...966...67A}, the daily shadow reaches a significance of up to $9.2\sigma$. That work focused on probing the IMF through the daily displacement of the shadow.

While LHAASO has the required statistics to measure the daily solar shadow, they do not yet have the required angular resolution.  For cosmic rays in this energy range, the angular resolution is about 0.5$^\circ$~\cite{2024ApJ...966...67A, 2024Innov...500695.}.  As shown in Fig.~\ref{fig:shadow_deconvolution} in the Appendix, realizing the full potential of our proposed technique would nominally require an angular resolution of about 0.1$^\circ$. However, we also demonstrate that a simple deconvolution technique could relax this requirement to 0.2$^\circ$. The feasibility of using such techniques with real observational data requires further investigation.  Upgrades to LHAASO that would improve the resolution of Milky-Way gamma-ray sources --- a longstanding goal --- would also help resolve the Sun.  We strongly encourage serious consideration of possibilities for this, as better understanding solar coronal fields would have many applications.

Finally, for context we note a related observable of the near-Sun magnetic environment.  The solar shadow is due to cosmic rays that hit the \textit{far side} of the Sun, with the shape and displacement of the shadow being affected by magnetic deflections. Cosmic rays that hit the \textit{near side} of the Sun may rarely be reversed from inward to outward in the photospheric fields, allowing them to produce outgoing pions and thus gamma rays from interactions in the photospheric gas~\cite{1991ApJ...382..652S}.  These gamma rays have been observed in the GeV range by EGRET and Fermi, and in the TeV range by HAWC~\cite{Orlando:2008uk, 2011ApJ...734..116A, Ng:2015gya, Tang:2018wqp, Linden:2018exo, HAWC:2022khj, Arsioli:2024scu}.  The details of their spectra and other observables are the subject of intense modeling efforts, which have explained some but not all features~\cite{Zhou:2016ljf, Mazziotta:2020uey, Linden:2020lvz, Li:2020gch, 2020MNRAS.491.4852H, Gutierrez:2022mor, Li:2023twp, Ng:2024ksu, 2024ApJ...973..118P, Griffith:2024jjy, Li:2025xxi, Puzzoni:2025hdk, delaTorre:2025llo, 2026ApJ..1002..178D}.  In future work, we will seek to more quantitatively connect cosmic-ray shadow formation and solar-disk gamma-ray emission.


\section{Simulation Setup}
\label{section:simSetup}

We focus on hadronic cosmic rays in the range 1--100 TeV, over which the cosmic-ray spectra and composition have been measured by several experiments~\cite{DAMPE:2019gys, Alemanno:2021gpb, CALET:2022vro, CALET:2023nif}.  At lower energies, magnetic deflections are large compared to the angular size of the Sun, making the shadow hard to observe. For reference, a 1~TeV proton in a 1~G field has a gyroradius of only $\sim$$0.05R_\odot$, leading to strong deflections that can wash out the shadow morphology. At higher energies, the deflections are small; a 100 TeV proton has a gyroradius of $\sim 5R_\odot$, approaching the ballistic regime where the shadow is primarily geometric.  For simplicity, we focus on protons in our calculations, though the relatively hardening spectrum of alpha particles in this energy range makes them important too~\cite{2011ApJ...728..122Y, 2010ApJ...714L..89A, Alemanno:2021gpb, CALET:2023nif}.  Magnetic deflections depend on rigidity; to be at the same rigidity, the energy of an alpha particle must be twice as high.  As we show below, the energy dependence of our results is modest, so using protons only is adequate for now.  In future work, we will account for the contributions of different cosmic-ray species (including the small component of antiprotons) when making predictions for experimental observations. For electron cosmic rays, the shadow has not yet been observed due to the small electron flux and limited electron--hadron separation in ground-based experiments. It could be an interesting target for space-based detectors with excellent particle identification.

\begin{figure*}[t]
    \centering
    \includegraphics[width=0.9\textwidth]{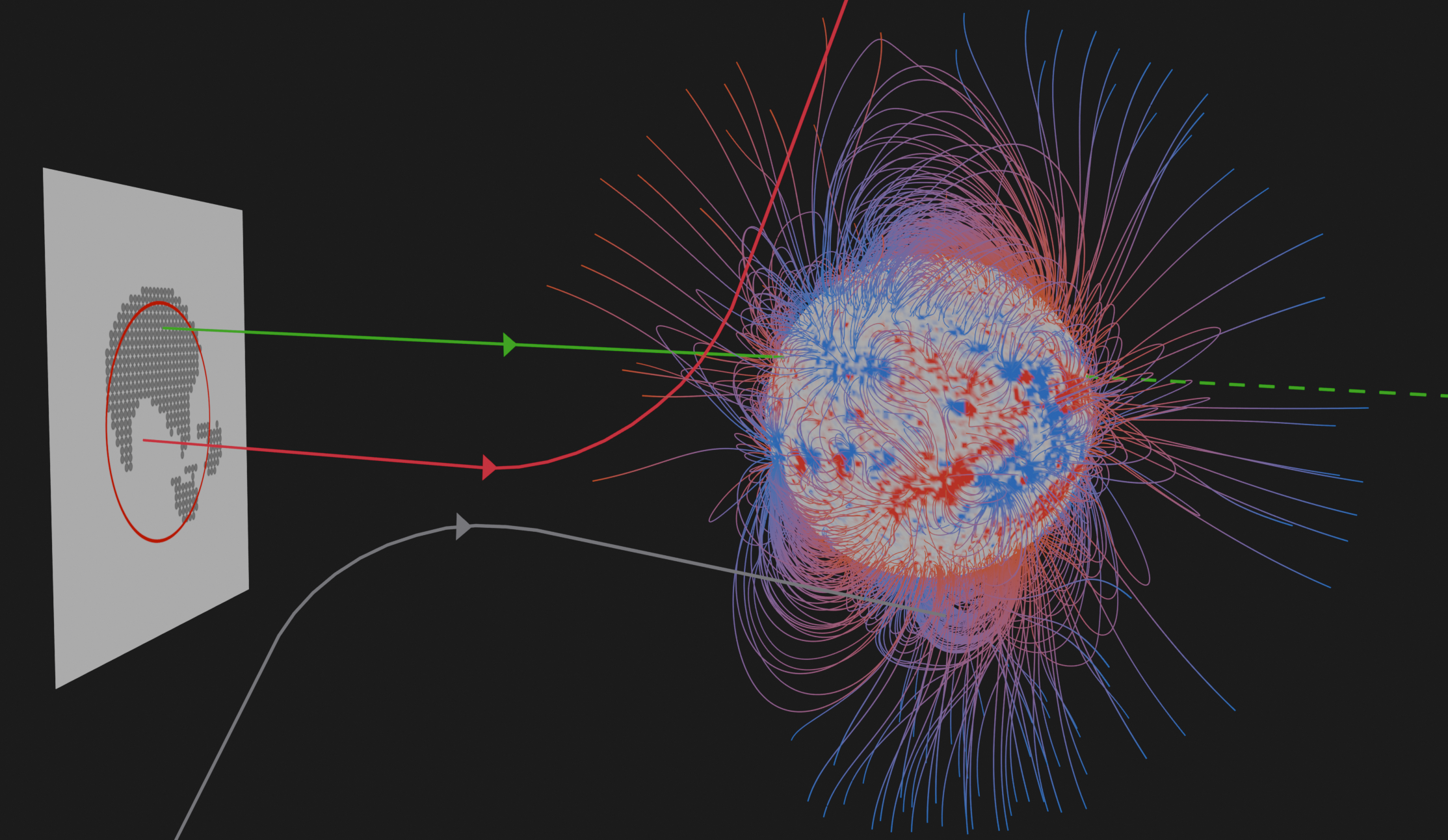}
    \caption{Schematic explanation of the backtracing simulation. Negative protons are shot from the observer plane. Particles that hit the Sun are registered as shadow-on (example green trajectory) and those that miss the Sun are shadow-off (example red trajectory).  Particles that would never reach Earth (example gray trajectory) are not simulated in the first place. The color indicates the field direction, with blue and red representing outward- and inward-directed fields, respectively.}
    \label{fig:backtracing_schematic}
\end{figure*}

We focus on the coronal fields, neglecting all other magnetic effects.  Because of the high energies we consider, we can neglect solar modulation in the heliosphere due to diffusion through magnetic turbulence, drifts in the large-scale heliospheric magnetic fields, convection by the solar wind, and adiabatic energy losses~\cite{2006SSRv..127..117H, 2013LRSP...10....3P, 2014AdSpR..53.1015S, 2022SSRv..218...33E, Li:2022zio}. This is especially true between the Earth and Sun, where the short distance also suppresses these effects~\cite{2013LRSP...10....3P, Rankin:2022poh}.  We can also largely neglect the IMF, which has a small impact on the overall shadow morphology and primarily influences the displacement of the solar shadow, as shown in previous Tibet AS$\gamma$ studies~\cite{TibetASgamma:1993qfo, Amenomori:1994aop, Amenomori:2000cq}. As shown in Fig.~\ref{fig:pfss_ps_comparison} in the Appendix, including a Parker spiral field in our calculations beyond the PFSS source surface does not significantly change the shadow morphology within our 20$R_\odot$ simulation domain.  We neglect the effects of CMEs because they are episodic, though they can affect the shadow at energies up to $\sim$3~TeV~\cite{TibetASg:2018tso}. Finally, we can neglect the small-scale features of the photospheric fields because shadow formation occurs well above the photosphere.

For the coronal fields, in our full calculations we adopt the PFSS extrapolation implemented in the Python package \texttt{pfsspy}~\cite{Stansby2020}, with the source surface radius set to $2.5R_\odot$ and using a logarithmic radial coordinate ($\rho=\ln R$) with 100 grid points starting from the $1R_\odot$ surface. The photospheric boundary condition is obtained from HMI/SDO magnetograms publicly available through the Joint Science Operations Center (JSOC)~\cite{JSOClookdata}. The input magnetogram is downsampled to a resolution of $180 \times 360$ in $(\theta,\phi)$. In this input data, the coronal environment is static within a single Carrington rotation. The daily variation of the field here is therefore due to the rotation of the Sun.  In future work, this can be generalized.

We simulate solar shadow formation using the backtracing technique, which has been widely adopted in previous cosmic-ray studies, e.g., Refs.~\cite{TibetASgamma:2013rjm, BeckerTjus:2019rqu, IceCube:2020bsn}. We developed our own code for this purpose, using the relativistic Boris pusher to integrate the particle trajectories~\cite{Ripperda:2017ujk}.  The basic idea of backtracing is to launch negative protons (we avoid calling these pseudoparticles antiprotons because it may be interesting to search for the shadow caused by real antiprotons, which would have the opposite overall deflection) from the observer side toward the Sun and identify those that are absorbed by the solar disk. Under time-reversal symmetry, this is equivalent to simulating the protons coming from all directions toward the Sun, keeping only the trajectories of protons that are eventually deflected toward the observer. This method substantially reduces computational cost by avoiding simulating irrelevant trajectories that never reach the observer. In the following, whenever we say protons, we mean negative protons sent from the opposite direction.

Figure~\ref{fig:backtracing_schematic} shows the configuration of our backtracing simulation, we inject cosmic-ray protons at specific energies from a square $xz$ observer plane with a width of $7R_\odot$. Because the IMF outside this region is neglected for the reasons given above, the injection plane is placed just beyond the radius of the PFSS source-surface at $y = -2.5R_\odot$ where the negative proton has an instantaneous velocity pointing in the $+y$ direction. We sample the 1--100~TeV kinetic energy range into 16 logarithmically spaced bins, corresponding to a spacing of 0.125 in $\log_{10}(E/{\rm TeV})$.  Below, we illustrate various results for example energies chosen from these bins.

In each simulation, 10,000 particles are launched simultaneously from a uniform $100 \times 100$ grid on the observer plane, rather than being continuously injected. For a given magnetic field configuration and cosmic-ray energy, each backtraced trajectory is deterministic and either hits or misses the Sun. The resulting shadow is therefore binary by construction, rather than being defined by an imposed threshold on a continuous deficit distribution.

Throughout our simulations, a particle is considered to have hit the Sun when its radial distance reaches $R\leq R_\odot$. We treat the photosphere as a perfectly absorbing boundary, neglecting the possibility of particles grazing the solar surface or escaping after magnetic reflection in the photospheric fields.


\section{Module A: Shadow Formation For Multipole Fields}
\label{section:moduleA}

In this section, we build physical intuition about how shadows form by considering idealized multipole fields.  This helps show how the 2D shadow morphology changes according to the 3D magnetic field topology.

\begin{figure}[t]
    \centering
    \includegraphics[width=0.98\columnwidth]{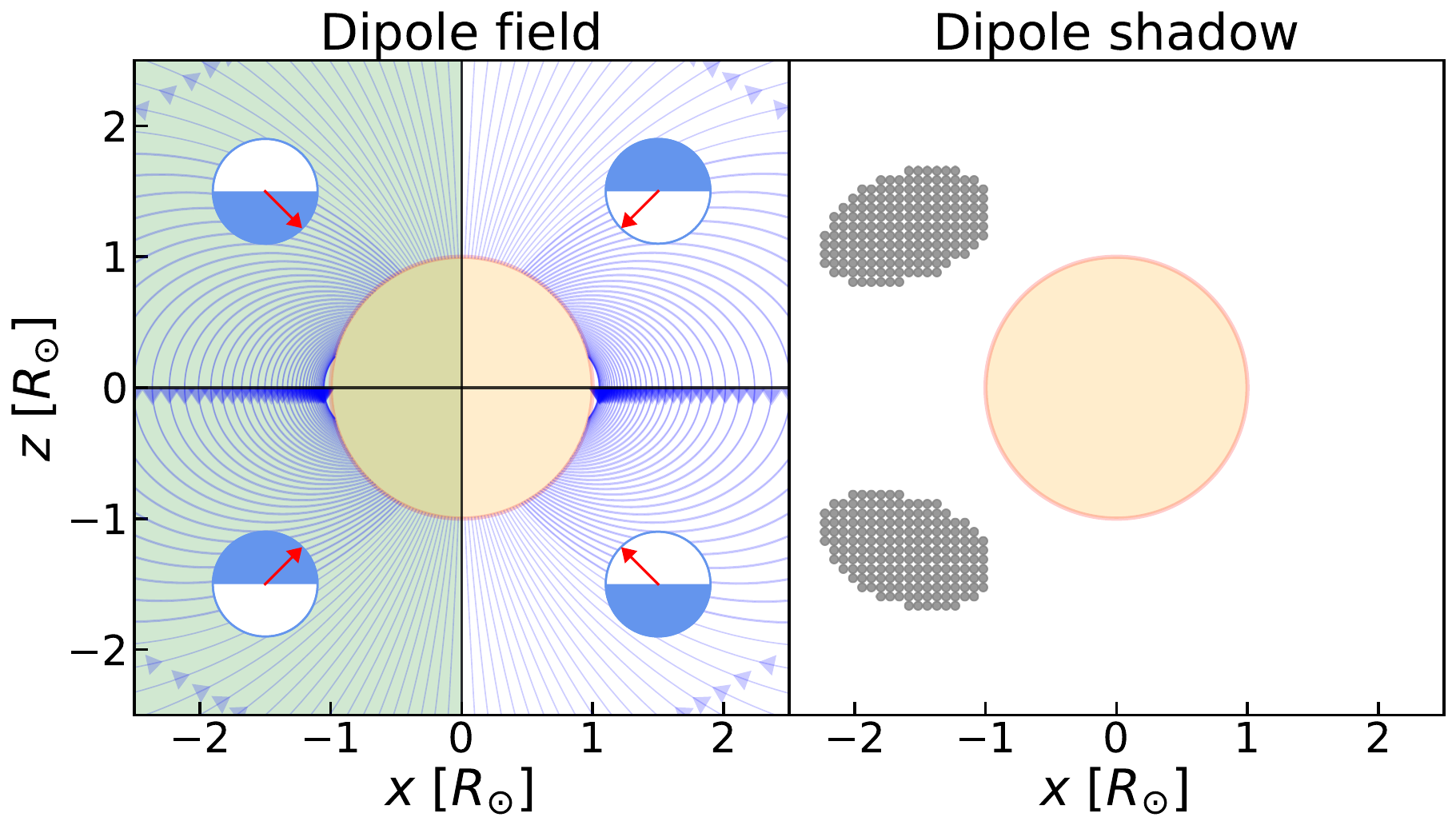}\\[3mm]
    \includegraphics[width=0.98\columnwidth]{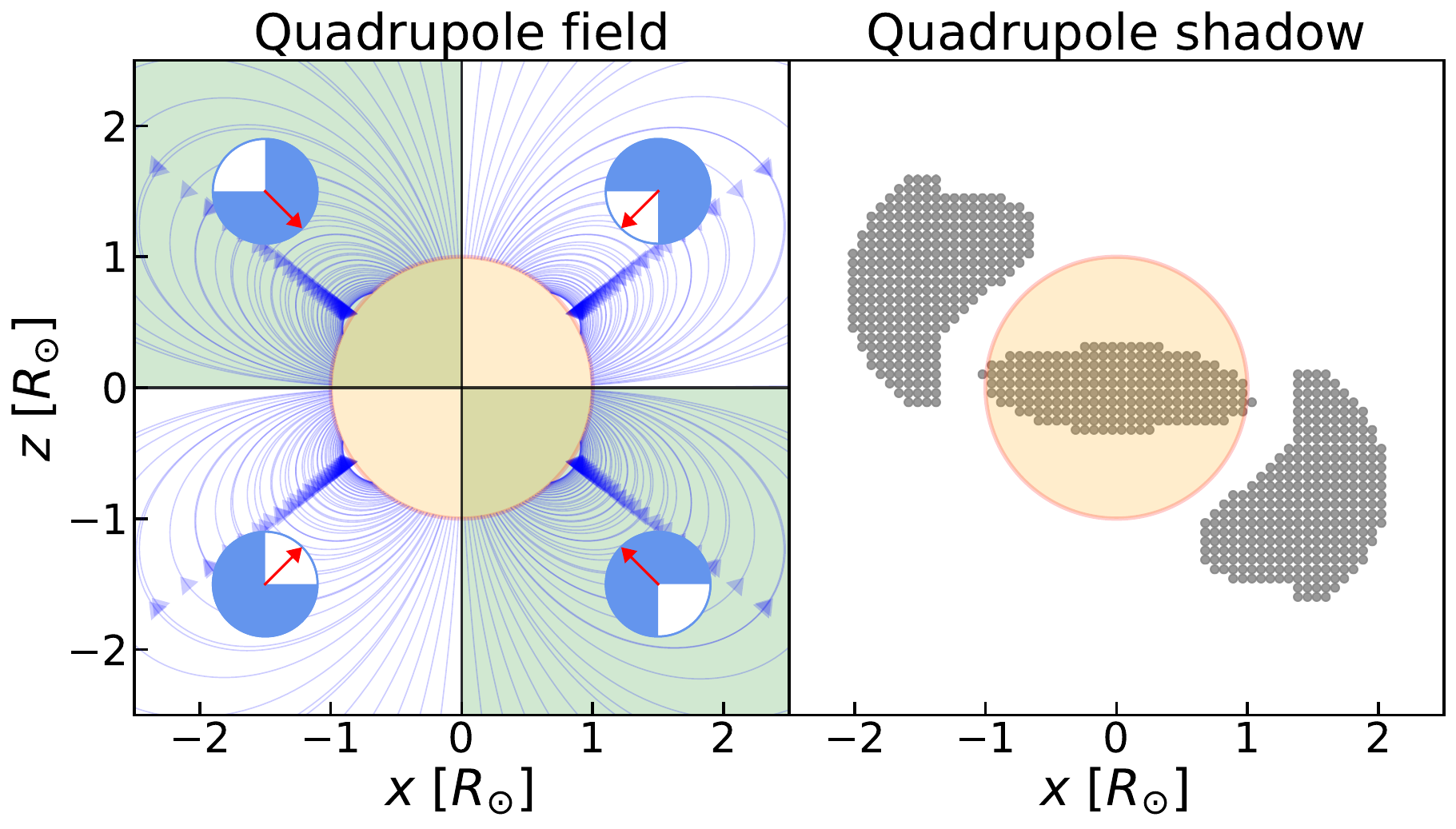}\\[3mm]
    \includegraphics[width=0.98\columnwidth]{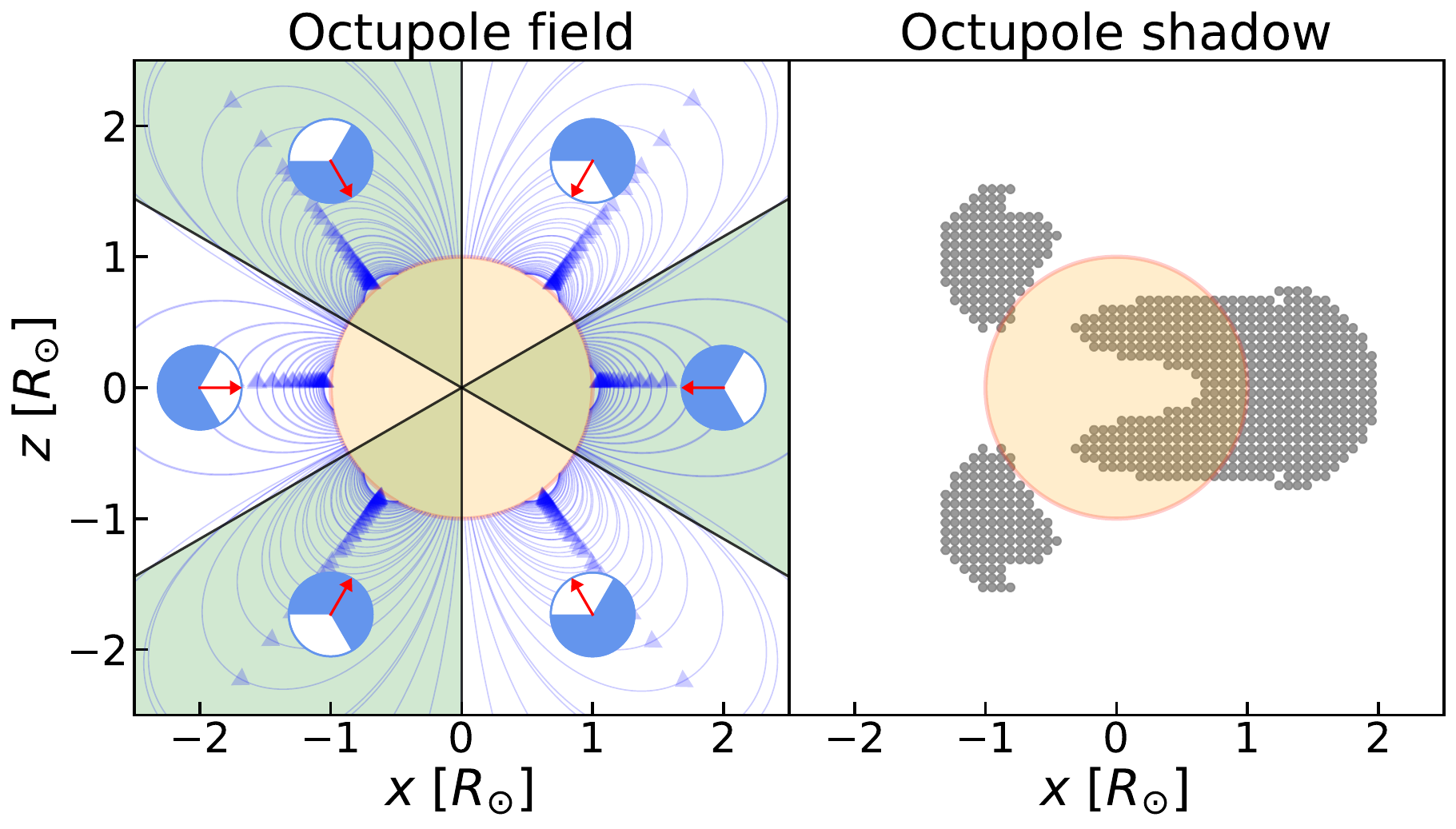}
    \caption{Multipole magnetic fields, as labeled (perpendicular slices at $y = 0$) and their corresponding solar shadows (gray dots) for 4.22~TeV cosmic rays. For each field sector, the range of possible Lorentz-force directions is shown by the blue region in the circle, while the red arrow shows the Lorentz-force direction required for a backtraced cosmic ray to hit the Sun and contribute to the shadow. This is possible only in the green-shaded sectors.}
    \label{fig:multipole_shadow}
\end{figure}

Figure~\ref{fig:multipole_shadow} shows the field lines for three simple cases --- dipole, quadrupole, and octupole --- each with the vertical axis chosen perpendicular to Earth's orbital plane. The magnetic field is given by $\mathbf{B}_\ell=-\nabla\Phi_\ell$, where the axisymmetric multipole scalar potential takes the form

\begin{equation}
    \Phi_\ell(R,\theta) =
    \frac{a_\ell}{R^{\ell+1}}P_\ell(\cos\theta),
\end{equation}
where $P_\ell$ is the Legendre polynomial of order $\ell$ and $a_\ell$ is the normalization coefficient. For all three multipole fields ($\ell=1,2,3$), we choose $a_\ell$ such that the magnetic-field strength at the solar equator ($R=R_\odot$, $\theta=\pi/2$) is 1~G.  Figure~\ref{fig:multipole_shadow} also shows the corresponding solar shadows for cosmic rays. These results are obtained using our backtracing simulation described in the previous section. In the shadow maps, each gray dot marks the initial position, on the observer plane at $y=-2.5R_\odot$, of a backtraced proton that eventually hits the Sun. This is a binary classification because each particle either hits or misses the Sun. As a reminder, this shows how the solar shadow would appear from Earth. These shadows show highly structured patterns that include islands.

Figure~\ref{fig:multipole_shadow} also introduces a schematic framework for understanding the resulting shadow patterns. With these simple fields, the bending effect from the Lorentz force accumulates coherently along the cosmic-ray trajectory. To capture the overall bending trend, we can simplify the problem of determining which cosmic rays will hit the Sun. For each angular sector, by comparing the set of possible Lorentz-force directions and the center-pointing direction required to bend a particle trajectory toward the Sun, we can determine which can form an island shadow.

\begin{figure}[t]
    \centering
    \includegraphics[width=0.98\columnwidth]{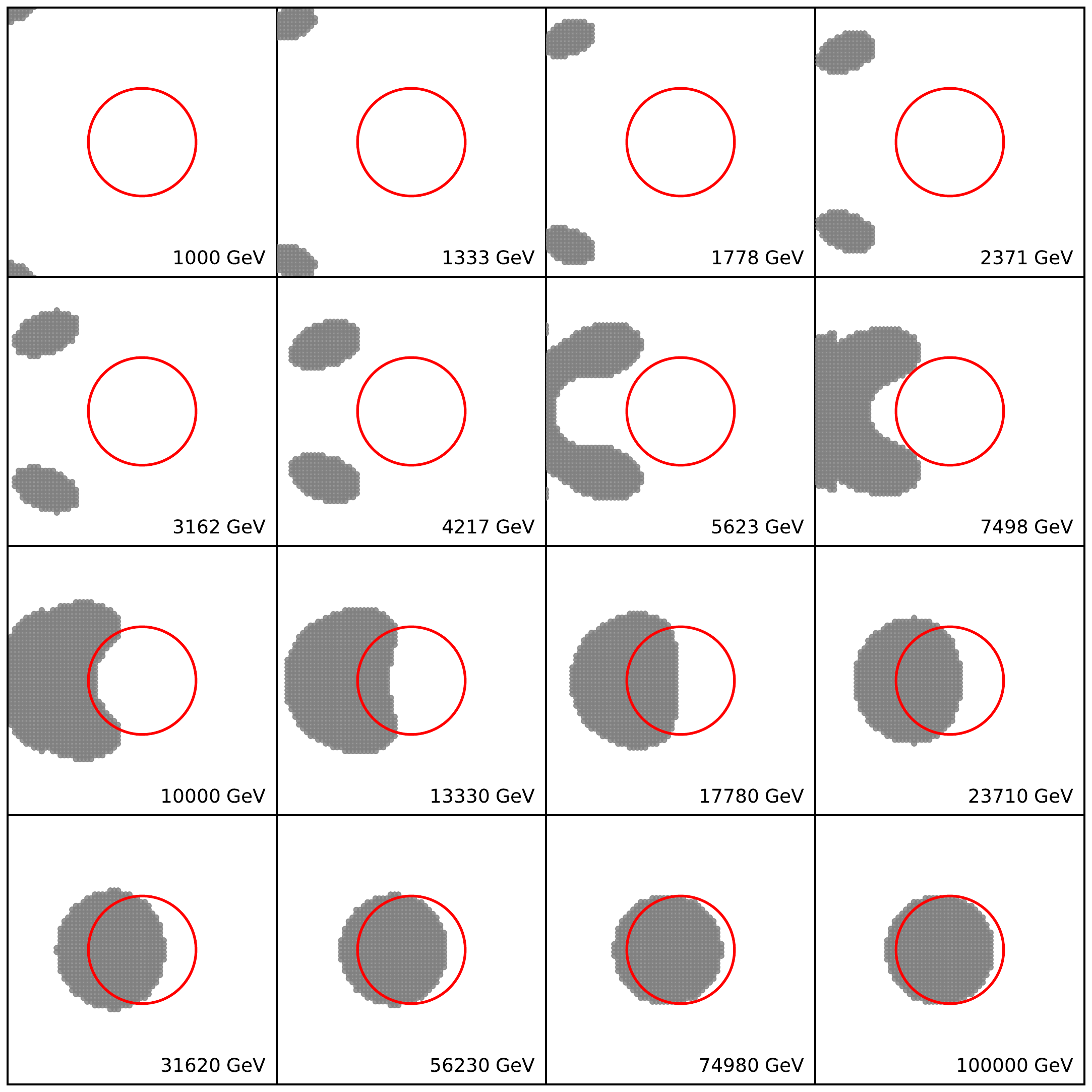}
    \caption{Shadow from a dipole field model for cosmic rays at selected log-spaced energies in the range from 1 to 100 TeV, starting in the upper left and increasing in typical reading order. The axis ranges are the same as in Fig.~\ref{fig:multipole_shadow}.}
    \label{fig:shadow_evolution}
\end{figure}

This approach can also help explain the east-west displacement of the solar shadow during solar minimum. During this period, the coronal magnetic fields are more dipole-like, and, as shown above, a dipole field preferentially produces shadowing on one side or the other of the Sun depending on the magnetic polarity. In contrast, during solar maximum, the field becomes more complex and resembles a higher-order multipole field. The shadow distributes across both sides of the Sun and the east-west preference is reduced.

In the quadrupole field case, the shadow contains a central structure. This is because there exists a horizontal line of magnetic field polarity inversion at $z = 0$.  Particles around that area experience less net magnetic deflection and thus preserve a straight trajectory and hit the Sun to form a shadow. Similar central features also appear in higher odd-order multipole fields but their characteristic size decreases as the multipole order increases. Moreover, the geometric argument described above implies that the sectors where the red arrow does not overlap with the blue filled region are not merely where shadow formation is less likely. Rather, in this simple picture, shadow formation is forbidden in these sectors. 

Figure~\ref{fig:shadow_evolution} shows the evolution of the shadow produced by a dipole field as the cosmic-ray energy varies. At low energies, the shadow consists of two separated islands. As the energy increases, these two regions gradually approach each other and merge into a C-shaped shadow, then eventually deform into the nearly geometric shadow expected at high energies. This behavior shows that the schematic approach is most useful in the low-energy regime, roughly 1--10 TeV, where magnetic deflection is strong enough to imprint local field topology onto the shadow morphology. 

For realistic coronal fields, the magnetic topology is more complex and no longer highly symmetric. Consequently, the schematic method described above becomes less effective. Nevertheless, the underlying condition for forming a localized shadow remains the same: the magnetic fields must be sufficiently coherent and have an appropriate orientation to deflect backtraced particles toward the Sun. Revealing the relationship between 3D field topology and 2D shadow morphology in realistic configurations therefore requires a more advanced analysis. However, this toy model illustrates the key principles of shadow formation that we explore with more realism in future sections.


\section{Module B: PFSS Fields and the Shadow Formation Radial Zone}
\label{section:moduleB}

In this section, we extend our analysis from idealized multipole fields to the more realistic coronal fields described by the PFSS model. As noted above, the PFSS model has shortcomings, but the ease of calculating it makes it a good example here.  While the previous section focused on how the angular structure of the shadow is determined by the magnetic-field topology, here our goal is to identify the radial region where the solar shadow morphology is mainly established and to understand its dependence on cosmic-ray energy. We then use these findings to develop a semi-analytical method to predict the shadow morphology.

\begin{figure}[t]
    \centering
    \includegraphics[width=0.8\columnwidth]{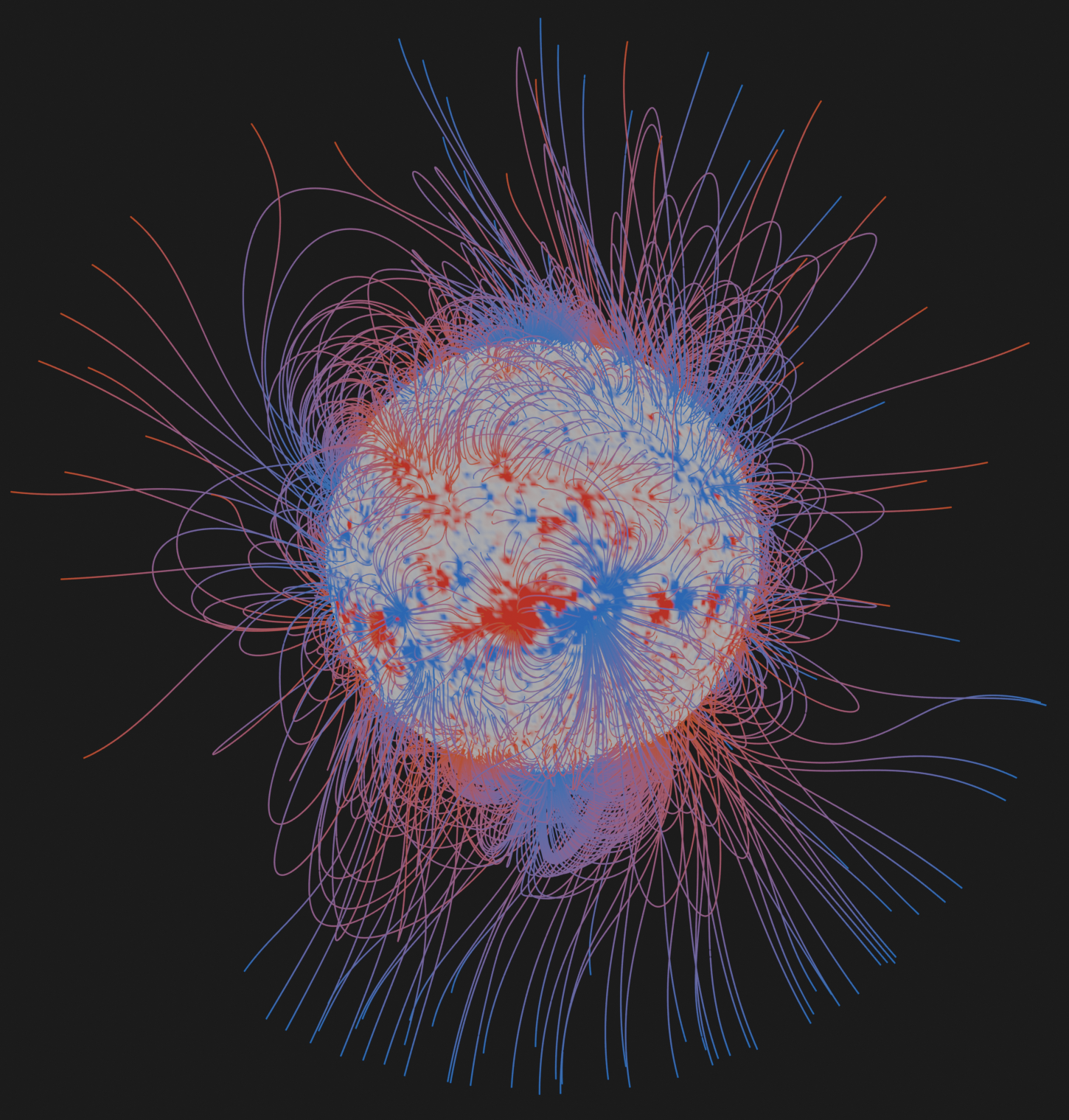}
    \caption{3D model of the PFSS field lines for the magnetogram of Carrington rotation 2145 (solar maximum). The field lines follow the same color scheme as in Fig.~\ref{fig:backtracing_schematic}.}
    \label{fig:3D_Bfield} 
\end{figure}

Figure~\ref{fig:3D_Bfield} shows an example of the complexity of the PFSS fields, where we have rendered the field lines from the output of our calculation with the \texttt{pfsspy}~\cite{Stansby2020}. This example is chosen to be at solar maximum.  There is a distribution of field lines, ranging from small closed loops, global structures, and open regions that connect with the IMF.  As a result, we expect that the resulting shadow morphology will be more complicated.

We first seek to determine the radial zone in which the shadow morphology is predominantly established. The final shadow $A_{\rm final}$ in our backtracing simulation is defined from the completed trajectories as the set of particles that eventually hit the Sun, traced back to their initial positions in the observer plane. In our simulation, all particles are launched simultaneously from the observer plane at propagation step $s=0$. We now define an \textit{intermediate shadow} $A(s)$ at the propagation step $s$ as the set of particles that contribute to the shadow at that step. This includes particles whose instantaneous velocity points toward the solar disk, together with particles that have already hit the Sun. In this way, $A(s)$ provides a snapshot of the shadow morphology that develops during the simulation.

To quantify how much of the final morphology has formed by step $s$, we compare $A(s)$ with the final shadow $A_{\rm final}$ using the Jaccard similarity:
\begin{equation}
    J(s) = \frac{|A(s)\cap A_{\rm final}|}{|A(s)\cup A_{\rm final}|},
\end{equation}
where the numerator is the pixel intersection of the intermediate shadow with the final shadow and the denominator is the pixel union of the two.  We first define the raw shadow completeness as
\begin{equation}
    C(s) = 2J(s)-1,
\end{equation}
and then normalize the completeness curve over the sampled propagation interval:
\begin{equation}
    C_{\rm norm}(s) = \frac{C(s) - C_{\min}}{C_{\max} - C_{\min}}.
\end{equation}
Thus, $C_{\rm norm}=0$ represents the initial stage of shadow formation, while $C_{\rm norm}=1$ represents the final stage.

\begin{figure}
    \centering
    \includegraphics[width=0.98\columnwidth]{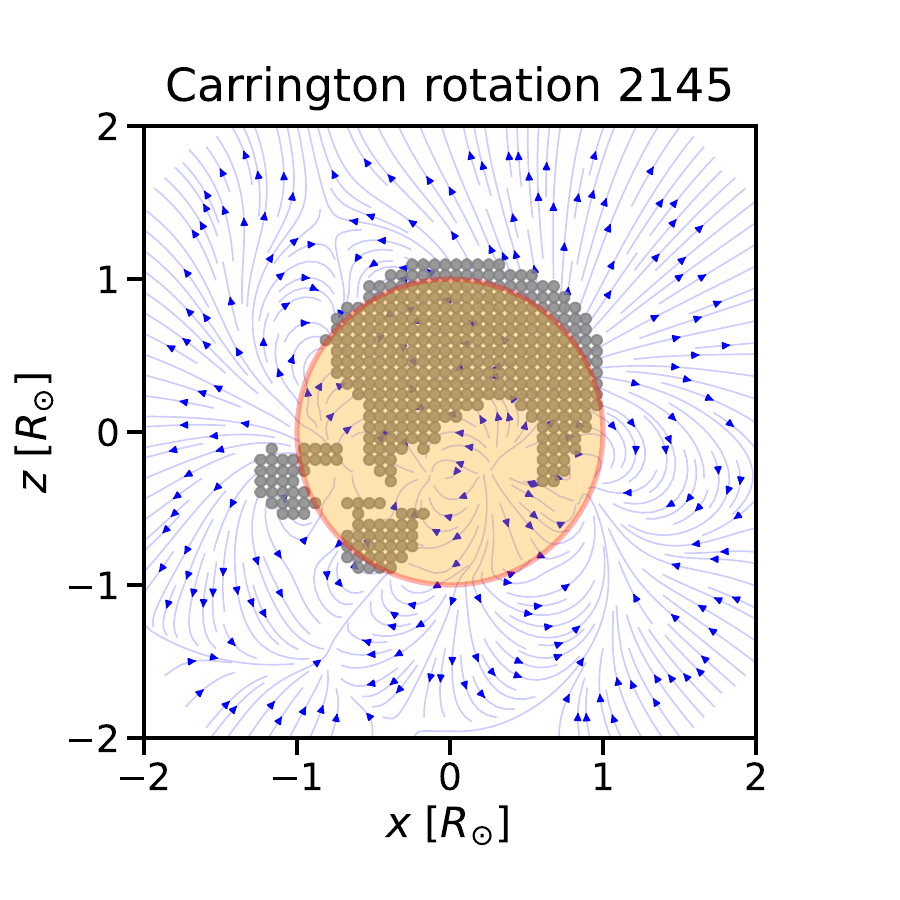}\\
    \vspace{1mm}
    \includegraphics[width=0.98\columnwidth]{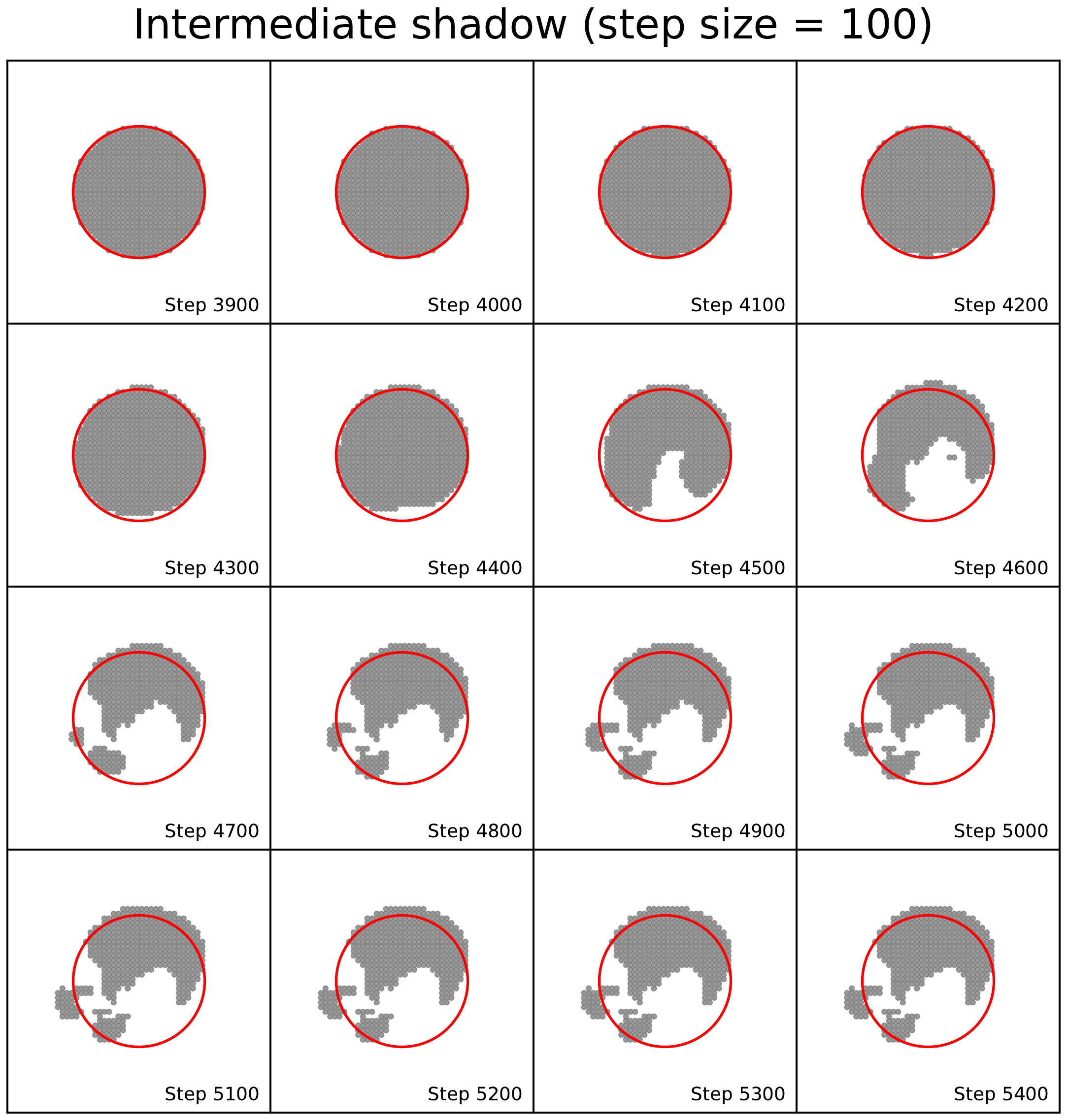}\\
    \caption{\textbf{Top panel:} Final shadow (gray dots) at step 6000 for 17.78~TeV cosmic rays during Carrington rotation 2145. For the PFSS field, we show the line-of-sight-averaged field between the observer and the Sun, projected onto the perpendicular plane at $y = 0$. The orientation is the same as in Fig.~\ref{fig:3D_Bfield}. \textbf{Bottom panel:} Evolution of the intermediate shadow $A(s)$, evaluated at intervals of 100 simulation steps, showing the shadow morphology established up to each propagation step $s$.}
    \label{fig:intmd_shadow}
\end{figure}

Figure~\ref{fig:intmd_shadow} shows the final shadow for 17.78~TeV cosmic rays during Carrington rotation 2145, a solar maximum period. Everything is the same as in Fig.~\ref{fig:3D_Bfield}.

Figure~\ref{fig:intmd_shadow} also shows the intermediate shadows at different propagation stages. The evolution begins with a solid geometric shadow because the negative protons are initially launched into the page directly toward the solar disk, so the intermediate shadow simply corresponds to trajectories intersecting the solar disk. As particles propagate closer to the Sun, magnetic deflections progressively imprint the characteristic structures of the final shadow. This evolution provides a direct way to identify the propagation stage, and therefore the radial region, where the shadow morphology is primarily established. The gradual evolution of the intermediate shadow is connected to the fact that almost all particles stay within either the shadow-on or shadow-off groups. The appearance and disappearance of a few shadow pixels between successive steps (e.g., the middle isolated feature at step 4600) reflect changes in individual particle trajectories and represent only minor variations in the overall gradual evolution of the shadow morphology.

\begin{figure}
    \centering
    \includegraphics[width=0.98\columnwidth]{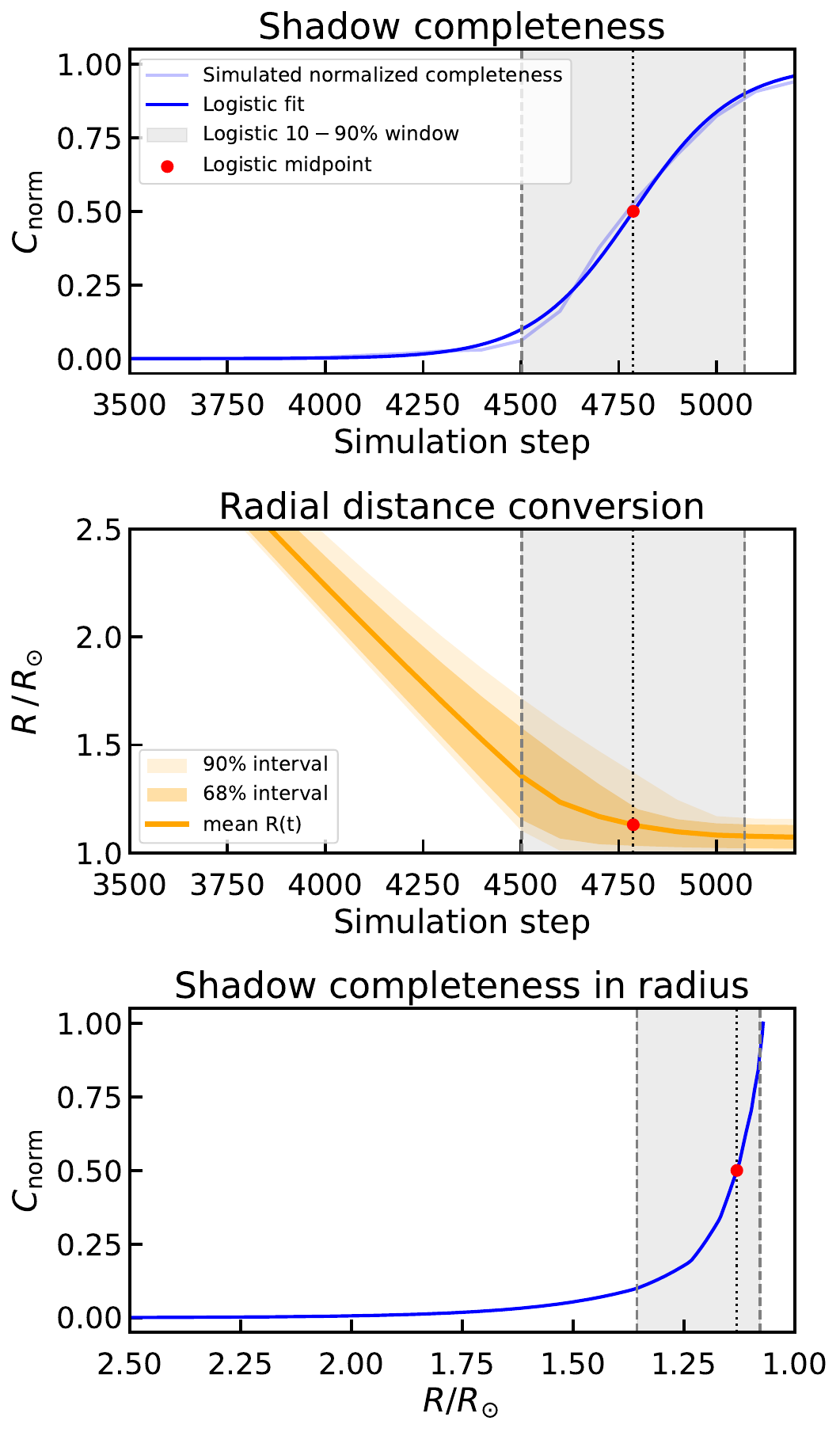}
    \caption{Shadow formation for 17.78~TeV cosmic rays during Carrington rotation 2145. The gray shaded regions show the logistic fit $10$--$90\%$ formation intervals, with the red markers indicating the fitted $50\%$ midpoint. \textbf{Top panel:} Shadow completeness in simulation step. \textbf{Middle panel:} Conversion between radial distance and simulation step for the average trajectory, with the dark and light orange shaded bands indicating the central $68\%$ (16th--84th percentiles) and $90\%$ (5th--95th percentiles) intervals of the radial distances of individual trajectories, respectively. \textbf{Bottom panel:} Shadow completeness in radius.}
    \label{fig:completeness}
\end{figure}

Figure~\ref{fig:completeness} shows the evolution of the shadow completeness with simulation step and then radius.  We fit the completeness curve, $C_{\rm norm}$, with a logistic function. The left and right boundaries of the formation window are then defined where the logistic function reaches $C_{\rm norm} = 0.1$ and $C_{\rm norm} = 0.9$. The red marker denotes the fitted midpoint at $C_{\rm norm} = 0.5$. This logistic $10$--$90\%$ interval shows where the intermediate shadow changes from nearly its initial geometric form into a morphology close to that of the final shadow, with the midpoint marking the characteristic step for shadow formation.

To map the simulation step onto a physical scale, we compute the mean radial distance of particles that contribute to the final shadow at each step. The fitted simulation-step boundaries of the 10--90\% completeness window then give the radial interval over which the shadow morphology is primarily established. As shown by the percentile interval bands, the radial dispersion is comparable to the width of the inferred shadow formation window but the trajectories remain predominantly confined to the low corona during shadow formation. Thus, the radial distances inferred from the mean trajectory is justified and should be interpreted as characteristic scales of shadow formation rather than sharp radial boundaries.

Note that the mean radial distance decreases more slowly toward the end of the simulation as particles approach the lower corona, where stronger magnetic fields cause greater deviations from straight-line trajectories, thereby increasing the infalling time. In this example, the rapid rise in completeness indicates that most of the final shadow structure forms over a relatively narrow range of propagation steps, approximately 4500--5000. This corresponds to a coronal region spanning only $R \simeq 1.08$--$1.31~R_\odot$, with the fitted midpoint occurring at step $\sim$4700, or $R \simeq 1.11~R_\odot$.

Repeating this procedure for different cosmic-ray energies and viewing angles, where the viewing angle is defined as the angular position of the observer around the solar rotation axis relative to a fixed reference longitude, we obtain the fitted midpoint radial distance, $R_{\rm mid}(E)$, as a function of cosmic-ray energy. This quantity defines the characteristic radial distance at which the shadow morphology is primarily formed. The same procedure can also be repeated for different Carrington rotations, allowing $R_{\rm mid}(E)$ to be compared across different solar periods.

\begin{figure}[t]
    \centering
    \includegraphics[width=0.98\columnwidth]{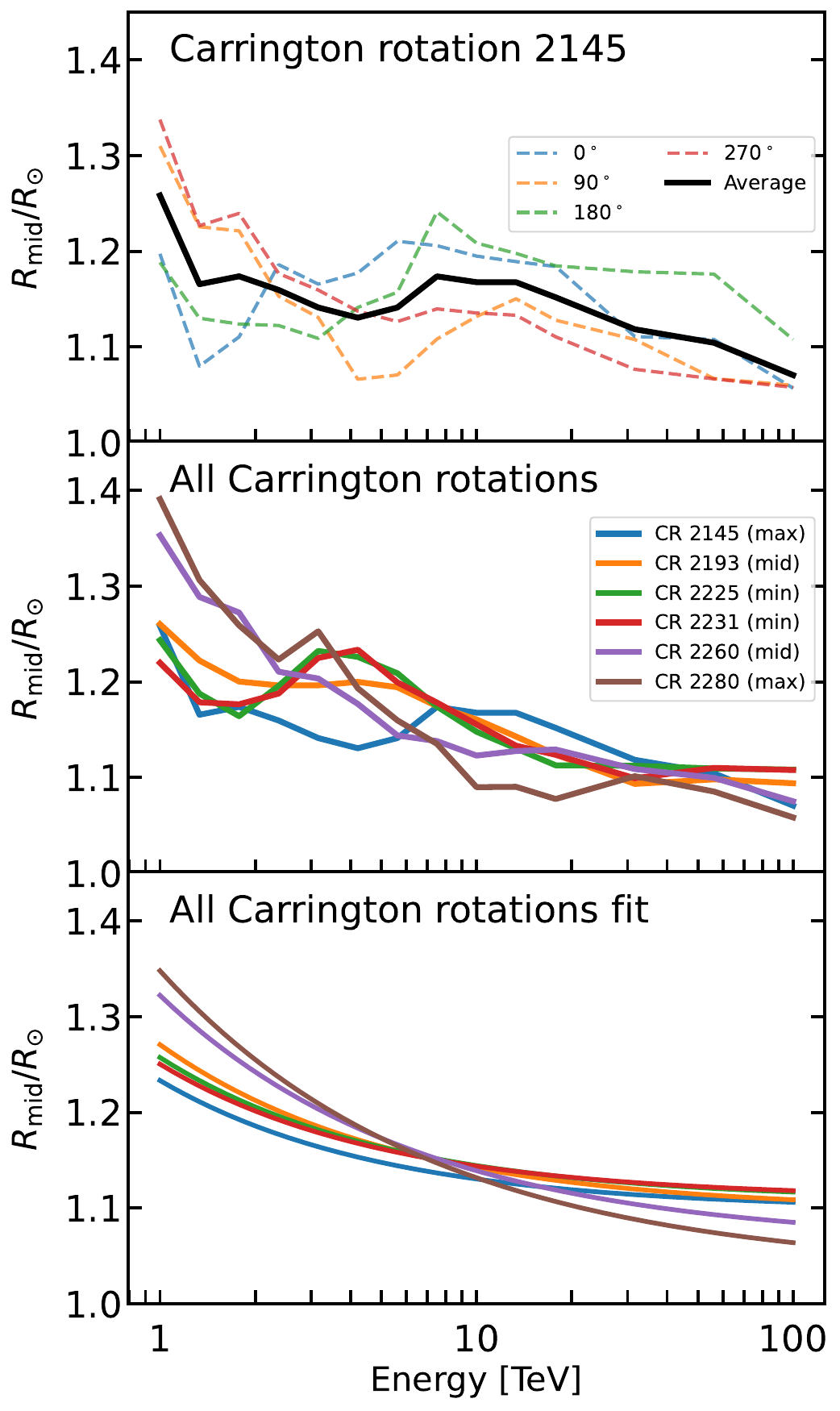}
    \caption{Characteristic shadow-forming radius, $R_{\rm mid}$, as a function of cosmic-ray energy. \textbf{Top panel:} Results for Carrington rotation 2145 from 1--100~TeV at four representative viewing angles, plus their average. \textbf{Middle panel:} Averaged $R_{\rm mid}$ for different Carrington rotations during 2014 to 2024. \textbf{Bottom panel:} Power-law fit of the middle panel.}
    \label{fig:rmid_vs_E}
\end{figure}

Figure~\ref{fig:rmid_vs_E} shows the results of the $R_{\rm mid}(E)$ summary. It indicates consistent trend across different Carrington rotations, with $R_{\rm mid}$ decreasing with increasing cosmic-ray energy. This behavior is expected, as higher-energy particles can only be deflected by stronger fields, which occur closer to the Sun. To quantify this, we fit the average trends with a power law,
\begin{equation}
    R_{\rm mid}(E) = m E^{-n} + c.
    \label{eq:r_mid_fit}
\end{equation}
The fit parameters $m$, $n$, and $c$ are phenomenological, and their connections to specific properties of the underlying magnetic-field geometry are not yet understood. Although there are some deviations from the fits, particularly for CR2260 and CR2280 (during Jul 2022 to Jan 2024), they capture the general behavior across many different magnetic configurations. Overall, the results indicate that the characteristic shadow-forming radius for $1$--$100~\mathrm{TeV}$ cosmic rays lies within $R \simeq 1.05$--$1.35\,R_\odot$, which is in the low corona.

\begin{figure}[t]
    \centering
    \includegraphics[width=0.82\columnwidth]
    {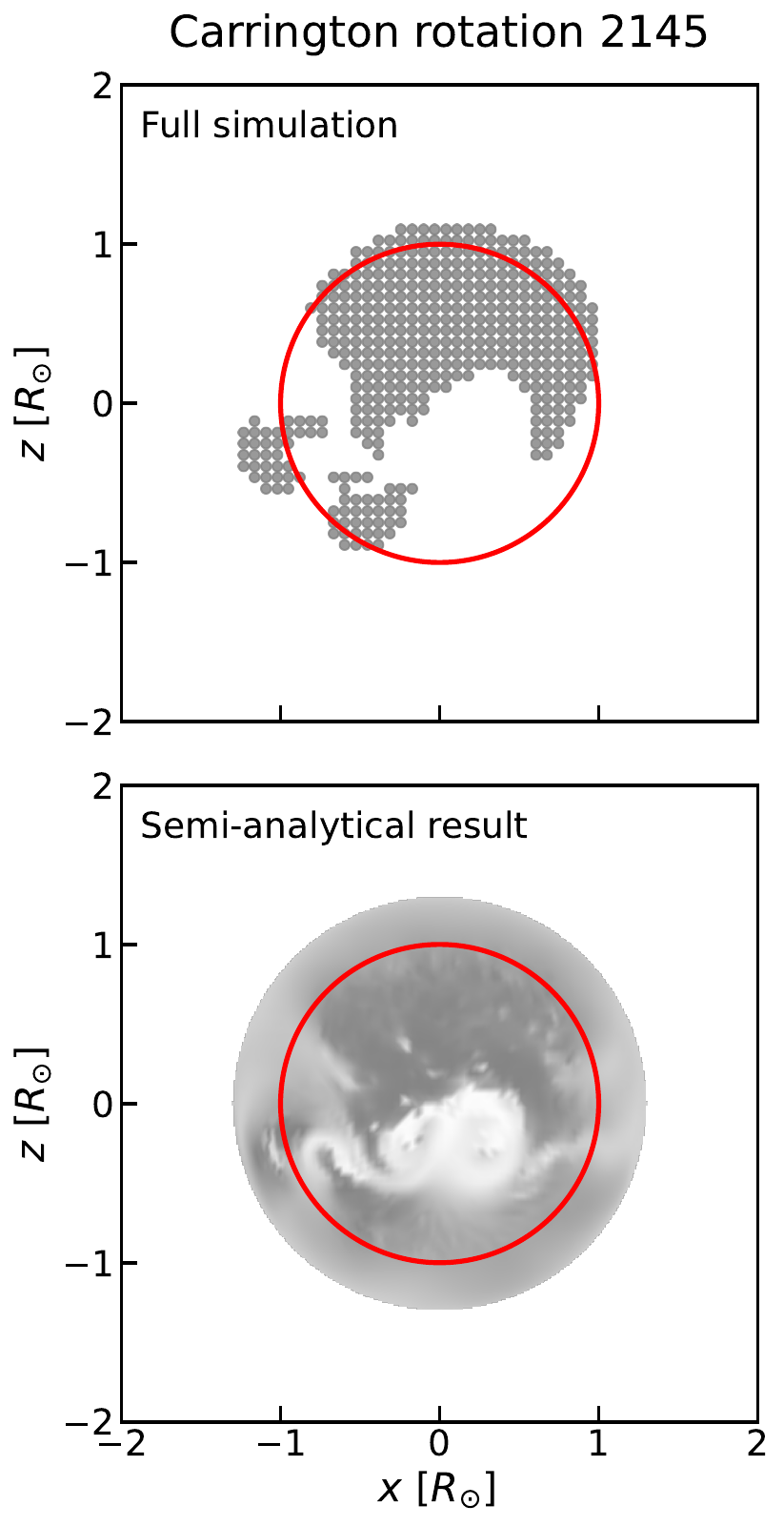}
    \caption{Comparison of shadow calculations with the same condition as in Fig.~\ref{fig:completeness}.  \textbf{Top panel:} Full backtracing simulation. Solid gray color indicates the binary nature of the simulated shadow. \textbf{Bottom panel:} Semi-analytic estimate. The generally good agreement confirms that shadow formation predominantly occurs within a narrow radial range. The grayscale indicates the degree of alignment of the final particle velocity with the direction toward the solar center, with stronger alignment indicating a greater likelihood of hitting the Sun.}
    \label{fig:semi_analytical}
\end{figure}

Exploiting this narrow range of relevant radii, the trajectory calculation can be greatly simplified using a semi-analytical calculation. We first determine the outer and inner radii from the $10$--$90\%$ completeness window of the full simulation. We then launch particles in the $+y$ direction from the outer radius and propagate them through the shell in a few steps, recording their velocities as they cross the inner radius. Finally, we estimate each particle's likelihood of contributing to the solar shadow using the cosine of the angle between its deflected velocity and the local inward surface normal.  This approximation accounts for the dominant, spatially coherent deflection near the Sun while avoiding the computational cost of integrating each trajectory all the way to the solar surface.

Figure~\ref{fig:semi_analytical} compares the shadow obtained from the full backtracing simulation with that predicted by the semi-analytical approximation. Although the semi-analytical result does not reproduce every small-scale feature of the simulated shadow, it recovers its principal structures, including the central circular void and the two separate island shadows at the bottom left corner. The semi-analytic technique provides a check that the shadow morphology is primarily determined within the shell. It can also be used to survey many magnetic-field configurations or Carrington rotations before performing computationally expensive full simulations.


\section{Module C: Correlations Between Coronal Fields and Shadows}
\label{section:moduleC}

In this section, we investigate the correlation between solar shadow morphology and the underlying coronal magnetic-field topology in a single solar rotation. We introduce the global shadow maps for combining different viewing angles and examine their evolution with cosmic-ray energy. We then compare these patterns with the PFSS magnetic-field structure to identify the field configurations that favor or suppress shadow formation.

\bigskip

\subsection{Global Shadow Map}

We first combine the shadow morphology from different viewing angles in Earth's orbital plane into a common global map. This is equivalent to combining different time periods within a Carrington rotation.  For each viewing angle, the simulated shadow in the observer plane is projected onto a virtual sphere with radius $R = 2\,R_\odot$, which is an arbitrary choice for display purposes. The projected shadow is then shifted in longitude according to the corresponding viewing angle, so that all viewing geometries are registered in a common angular coordinate system centered on the Sun.

\begin{figure}[t]
    \centering
    \includegraphics[width=0.98\columnwidth]{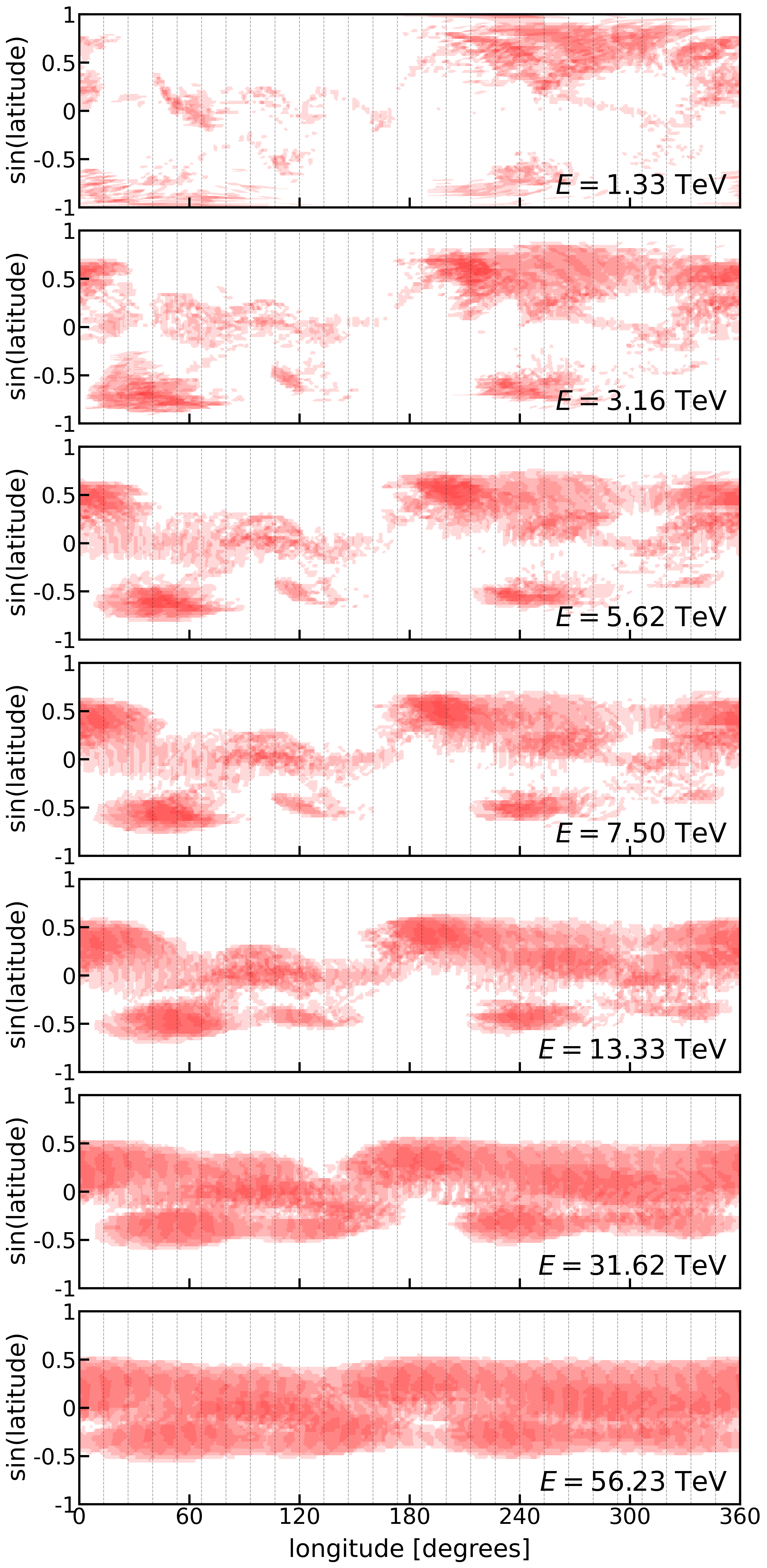} 
    \caption{Global shadow map for Carrington rotation 2145 and how it evolves with increasing cosmic-ray energy. Color intensity is proportional to shadow count. To extract the shadow at a particular viewing angle, center at the corresponding longitude and extend both sides by \(30^\circ\).}
    \label{fig:global_shadow}
\end{figure}

Figure~\ref{fig:global_shadow} shows the resulting global shadow maps for Carrington rotation 2145 at different cosmic-ray energies. Each panel combines shadows from multiple viewing angles and displays the accumulated shadow count in longitude and $\sin(\mathrm{latitude})$, where the latter is not the usual $\cos$ because the angle is zero at the equator.  The shadow count at each point is defined as the number of viewing angles for which that point lies within the shadow-on region. Thus, a shadow count of $N$ indicates that the point lies within the shadow-on region for $N$ different viewing angles. This global representation allows the shadow morphology to be compared directly with large-scale magnetic structures on the solar surface.  It may be helpful to imagine the correlations between surface structures in the virtual sphere at $R = 2\,R_\odot$ and the real sphere near the solar surface.

The global shadow is not uniformly distributed. Instead, it forms extended bands, gaps, and loop-like regions. This is why it is valuable to view the daily shadows.  These structures evolve systematically with cosmic-ray energy. At lower energies, stronger magnetic deflections produce more scattered and isolated shadow patterns, while at higher energies, shadows at different facing angles yield a similar geometric shape because particles are approaching the ballistic limit. They combine horizontally to form a band at the scale of the solar disk.  (Setting the virtual sphere arbitrarily at $R = 2\,R_\odot$ sets the extent of this band.)

The global shadow also provides insight into the observational timescales needed to resolve these structures. Because a full solar rotation takes approximately 27 days, a longitudinal interval of $\sim13^\circ$ corresponds to one day. Although daily measurements are desirable for resolving small-scale structures at lower energies, longer integration times may be sufficient at higher energies, where the shadow morphology varies more gradually with longitude.

This multi-energy sequence shows a coherent evolution of shadow-on and shadow-off morphology. For example, a roughly circular shadow-off region (white void) near $\mathrm{longitude} \sim 190^{\circ}$ and $\sin(\mathrm{latitude}) \sim -0.25$ persists but shrinks with increasing energy, suggesting that this location is associated with a distinct magnetic-field structure. As discussed below, this region usually corresponds to a near-radial magnetic topology. Importantly, the global maps indicate that the shadow morphology is controlled by the large-scale organization of the coronal fields rather than by random local fluctuations.

\subsection{Heuristic Preference Score}

\begin{figure*}
    \centering
    \includegraphics[width=0.8\textwidth]{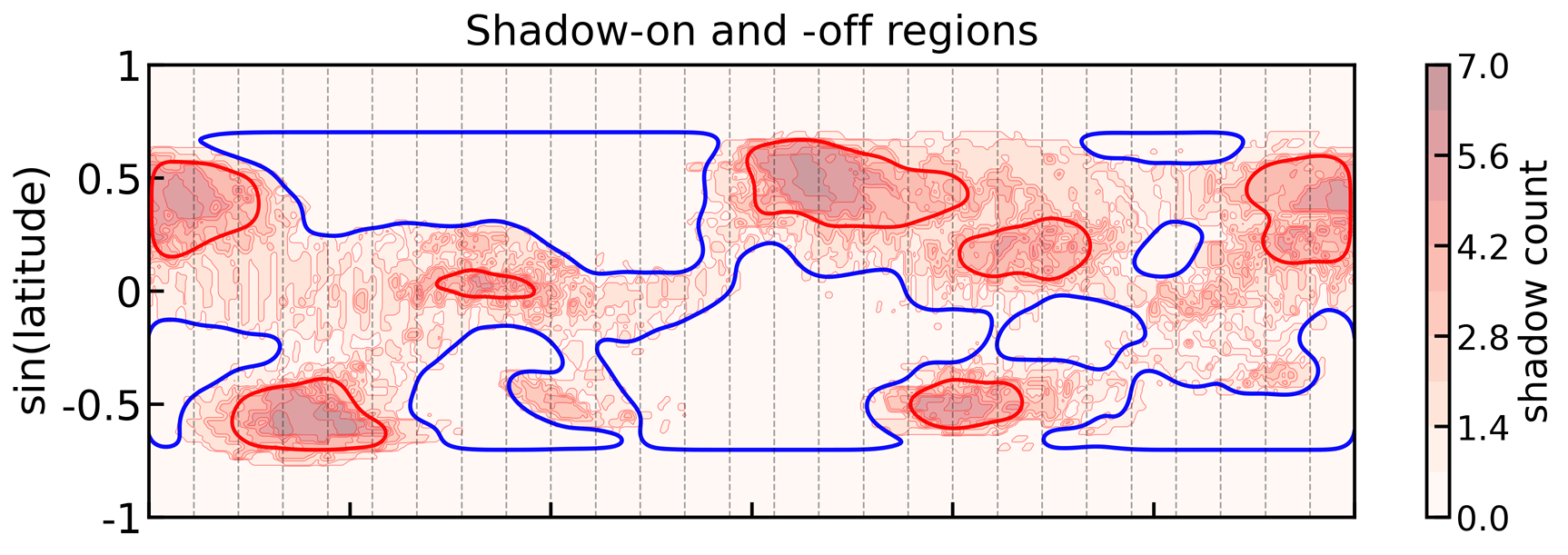}
    \includegraphics[width=0.8\textwidth]{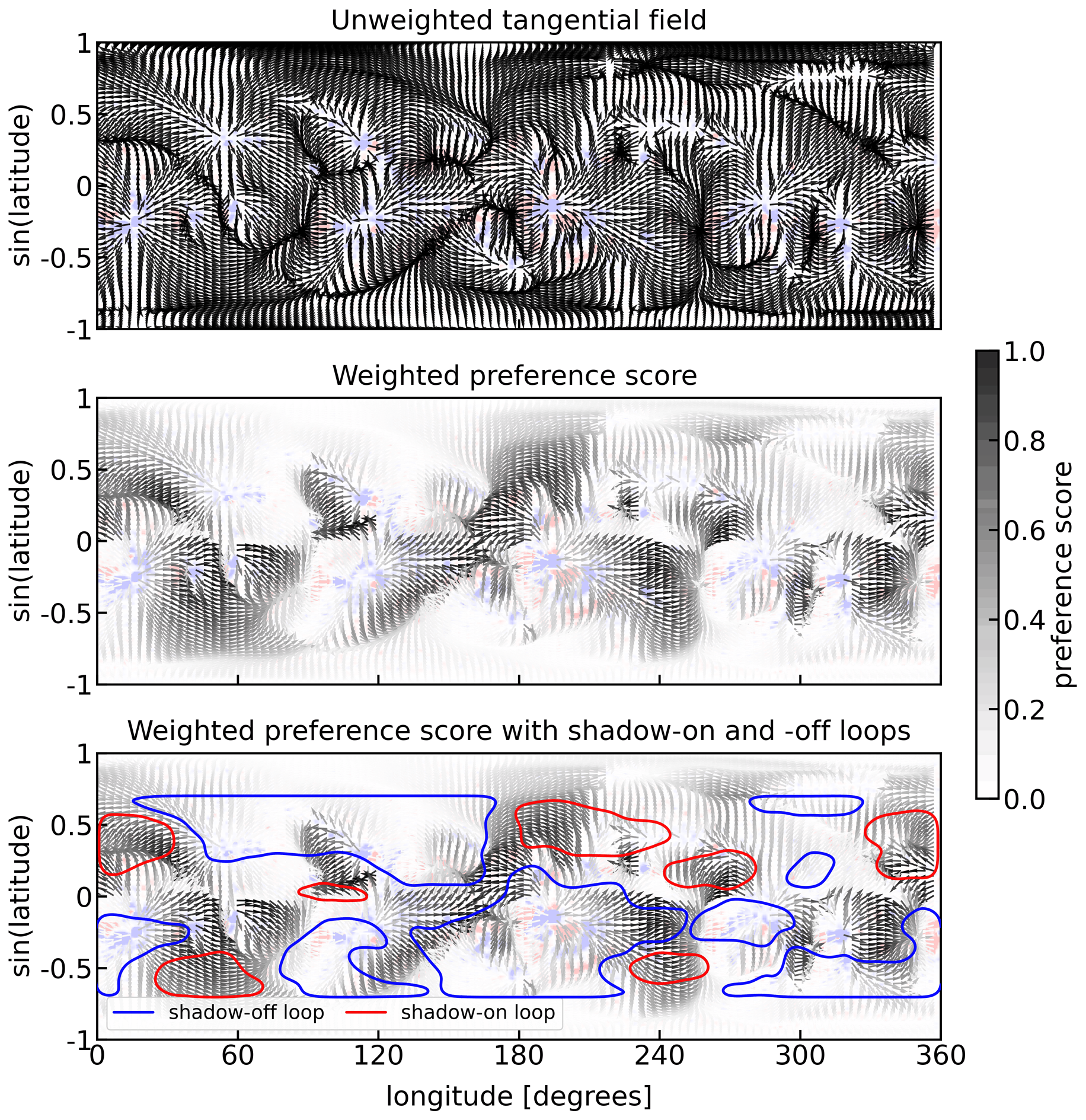}
    \caption{Comparison between the PFSS tangential surface field and the global shadow morphology for Carrington rotation 2145, which corresponds to solar maximum. \textbf{First panel from the top:} Shadow-off loop regions in blue and the shadow-on loop regions (shadow count $>3$) in red, overlaid on the 7.5 TeV global shadow shown in Fig.~\ref{fig:global_shadow}. \textbf{Second panel:} Unweighted tangential PFSS magnetic field at $R=1.13\,R_\odot$, where each black arrow indicates the local tangential magnetic field direction. The background red and blue colors indicate the polarity of the radial magnetic field.  \textbf{Third panel:} Same vector field weighted by the preference score defined in Eq.~\eqref{eq:shadow_weight}. \textbf{Fourth panel:} Overlay of the shadow-on and shadow-off regions on the weighted preference map, illustrating their correlation.}
    \label{fig:global_shadow_correlation}
\end{figure*}

Figure~\ref{fig:global_shadow_correlation} compares the 7.5~TeV global shadow morphology with the PFSS tangential magnetic-field topology. The first two panels show the shadow-on versus shadow-off regions (outlined with red versus blue) and the tangential direction of the PFSS field at $R=1.13\,R_\odot$, derived from the fitted $R_{\rm mid}(E)$ in Eq.~\eqref{eq:r_mid_fit}. In the second panel, each arrow represents the local tangential magnetic-field direction, and the collective pattern of neighboring arrows reveals the local field coherence and orientation. Near-radial magnetic structures often appear as convergent or divergent patterns in the tangential field, whereas more horizontal magnetic structures tend to exhibit coherently aligned arrows. Regions dominated by near-radial magnetic structures tend to suppress shadow formation, whereas regions where the structures are more tangential and have the appropriate orientation tend to favor shadow formation.

This behavior can be understood from the particle-deflection geometry. For a shadow to form, similar to the argument given in the multipole field case in Sec.~\ref{section:moduleA}, the backtraced cosmic rays must be deflected coherently toward the solar disk. This imposes two qualitative requirements on the magnetic-field topology. First, the relevant field must be locally coherent, so that particles on nearby trajectories experience similar deflections. In contrast, near-radial field regions tend to produce more isotropic and divergent deflections, preventing trajectories from being coherently focused onto the Sun and thus favoring the shadow-off morphology. Second, the field must have the appropriate orientation, so that the resulting Lorentz force points toward the solar disk. In the projected geometry considered here, shadow formation is favored when tangential magnetic fields deflect particles toward the central latitude region, whereas tangential fields of the opposite polarity deflect particles away from this region, suppressing shadow formation.

To quantify this correspondence, we define a heuristic preference score for the PFSS tangential vector field. This score is designed to favor magnetic-field configurations that are expected to guide backtraced particles toward the solar disk and to suppress configurations associated with incoherent or radially divergent deflections. The score is defined in terms of three weights as
\begin{equation}
    S = W_{\rm dir} \, W_{\rm coh} \, W_{\rm lat},
\label{eq:shadow_weight}
\end{equation}
where $W_{\rm dir}$ selects the preferred Lorentz-force orientation, $W_{\rm coh}$ favors locally coherent tangential-field directions, and $W_{\rm lat}$ suppresses high-latitude edge regions because those regions require a larger magnetic deflection to hit the Sun. The multiplicative form is chosen to suppress the score whenever any of the three conditions is poorly satisfied. In future work, we will explore more general forms of $S$ that account for the relative importance of the three factors by introducing an additional exponent for each weight.

The directional weight $W_{\rm dir}$ favors left-pointing tangential magnetic-field vectors in the northern hemisphere and right-pointing vectors in the southern hemisphere. For negative protons propagating into the page, this field orientation gives a Lorentz-force deflection toward the central latitude region of the solar disk. We first define
\begin{equation}
    s_{\rm lat}
    =
    \begin{cases}
        -1, & \sin (\rm lat) \geq 0,\\
        +1, & \sin (\rm lat) < 0,
    \end{cases}
\end{equation}
and then
\begin{equation}
    W_{\rm dir} = \frac{1}{2} \left( 1 + \vec{s_{\rm lat}} \cdot \hat{u} \right),
\end{equation}
where $\hat{u}$ is the normalized longitudinal component of the tangential field and $\vec{s_{\rm lat}}$ is a unit vector $(s_{\rm lat}, 0)$.

The local coherence weight suppresses radially divergent regions by penalizing the divergence of the locally smoothed unit-vector field. We first smooth the normalized tangential components in order to capture the larger scale structure,
\begin{equation}
    \hat{u}_{\sigma}=G_{\sigma_{\rm coh}} *\hat{u}, \qquad\hat{v}_{\sigma}=G_{\sigma_{\rm coh}} * \hat{v},
\end{equation}
where $\hat{u}$ and $\hat{v}$ are the normalized longitudinal and latitudinal components of the tangential field, respectively, and $G_{\sigma_{\rm coh}}$ is a Gaussian smoothing kernel with $\sigma_{\rm coh} = 3~\rm cells$, approximately $10^\circ$ in longitude and $6^\circ$ in latitude. The coherence weight is then defined as

\begin{equation}
    W_{\rm coh} = \exp \left [- \left( \frac{ \left| \nabla_{\perp} \cdot \left( \hat{u}_{\sigma} , \hat{v}_{\sigma} \right) \right| }
    {D_{0}} \right)^{p_{\rm div}} \right],
\end{equation}
where $D_{0}$ is set by the selected percentile of the absolute divergence distribution and $p_{\rm div}$ (nominally 2) controls how sharply divergent regions are suppressed. The final score is clipped to $0 \leq S \leq 1$.

The latitude weight is defined as
\begin{equation}
    W_{\rm lat} = \exp \left[ - \left( \frac{ | \sin \lambda | } {a_{\rm lat}} \right) ^ {p_{\rm lat}} \right],
\end{equation}
where $\lambda$ is latitude, $a_{\rm lat}=0.82$, and $p_{\rm lat}=4$. These empirical values are chosen to suppress the preference score beyond the latitude boundaries set by the arbitrary choice of the display sphere radius.

Figure~\ref{fig:global_shadow_correlation} shows that many shadow-on regions overlap with high-score tangential-field structures, while shadow-off regions tend to coincide with low-score or incoherent regions. This supports the interpretation that the global shadow morphology is shaped by the coronal magnetic-field topology, with coherent, favorably oriented tangential fields enhancing shadow formation, whereas radial or divergent field structures suppress it. In 3D coronal fields, this suggests that low-lying horizontal loops with the preferred hemisphere-dependent orientation favor shadow formation, whereas open, predominantly radial field lines tend to suppress it. Combining this correlation with the characteristic shadow-forming radii ($R\simeq1.05$--$1.35R_\odot$) identified through the shadow completeness analysis in Sec.~\ref{section:moduleB}, we expect low-lying loops within $R\lesssim1.35R_\odot$ to be particularly relevant to shadow-on formation, as they can provide the necessary deflections within the radial zone where the shadow morphology is primarily established. Larger loops may deflect particles too early, causing them to miss the Sun. Shadow-off regions are less diagnostic: taller structures may also prevent impacts, and the absence of a shadow does not uniquely constrain the field geometry.

Figures~\ref{fig:global_shadow_correlation_2193} and \ref{fig:global_shadow_correlation_2225} in the Appendix show the same comparison as in Fig.~\ref{fig:global_shadow_correlation}, but for Carrington rotations 2193 and 2225. These Carrington rotations are chosen to represent the declining phase of the solar cycle and solar minimum, respectively, in contrast to the solar maximum period shown in Fig.~\ref{fig:global_shadow_correlation}. As these figures show, the correlations persist across different phases of the solar cycle, although they become less obvious toward solar minimum as the global shadow morphology approaches a broad, continuous band.

\section{Discussion and Conclusions}
\label{section:conclusions}

While cosmic-ray \textit{sources} are obscured by magnetic deflections during propagation over long distances, we can observe cosmic-ray \textit{sinks} due to the Sun~\cite{PhysRev.108.450, 2006AdSpR..38..936A, Zhu:2011rgc, TibetASgamma:2013rjm, Enriquez-Rivera:2015kft, BeckerTjus:2019rqu, KM3NeT:2022pfm, IceCube:2020bsn, Cui:2023gco, 2024ApJ...966...67A, 2024Innov...500695., Xia:2026hxf} and Moon~\cite{PhysRevD.47.2675, Bartoli:2011qe, IceCube:2013uto, HAWC:2018ffu, KM3NeT:2022pfm, Cao:2025nfo}.  The solar shadow is of particular interest because of the Sun's complex magnetic fields, which are not fully understood, especially in the corona, where direct measurements are not yet available.  In principle, because cosmic rays are well-measured at Earth~\cite{Consolandi:2016fhd, DAMPE:2019gys, CALET:2022vro, DAMPE:2023pjt} and minimal propagation effects are expected between the Earth and Sun at the high cosmic-ray energies considered here~\cite{2006SSRv..127..117H, 2013LRSP...10....3P, 2014AdSpR..53.1015S, 2022SSRv..218...33E, Li:2022zio, Rankin:2022poh}, we can use cosmic rays as a new probe of the dynamical solar coronal fields.

In this paper, we take the first steps towards this.  Previous studies of the solar shadow have focused on its properties integrated over long time periods, washing out information about local magnetic structures~\cite{PhysRev.108.450, 2006AdSpR..38..936A, Zhu:2011rgc, TibetASgamma:2013rjm, Enriquez-Rivera:2015kft, BeckerTjus:2019rqu, KM3NeT:2022pfm, IceCube:2020bsn, Cui:2023gco, 2024ApJ...966...67A, 2024Innov...500695., Xia:2026hxf}. However, recent observations from LHAASO have demonstrated the feasibility of daily solar shadow measurements~\cite{2024Innov...500695.}, even if they do not yet have sufficient angular resolution.  Here we provide the first theoretical study of the detailed 2D morphology of the daily solar shadow and its connection to the underlying 3D coronal magnetic fields. This establishes a framework for a new independent probe of local magnetic structures in the solar corona.

We approach this question through three modules of increasing complexity. First, using simple multipole fields, we demonstrate the close connection between magnetic field topology and shadow morphology, which builds physical intuition.  Second, using more realistic coronal fields described by the PFSS model~\cite{Stansby2020}, we identify the radial region where the shadow morphology is predominantly established.  We also develop a semi-analytical calculation to approximate the shadow morphology without relying on full particle simulations. Third, by combining the shadow morphologies at different viewing angles into a common representation, which we call the global shadow map, we investigate the correspondence between shadow-on and shadow-off regions and the tangential coronal magnetic-field structures at the characteristic shadow-forming radius.

One key result is that the morphology of the solar shadow is predominantly established within a narrow radial zone of the low corona. For cosmic-ray energies of 1--100 TeV, the characteristic shadow-forming radius lies within approximately $1.05$--$1.35R_\odot$, decreasing with increasing cosmic-ray energy. Within this radial zone, shadow formation is favored by coherent tangential magnetic fields with the appropriate orientation, which are naturally associated with bundles of low-lying coronal loops with characteristic heights of $0.05$--$0.35R_\odot$ above the solar surface. This characteristic height range is inferred from the shadow-forming radial zone identified in Sec.~\ref{section:moduleB} and is consistent with our inspection of the corresponding local coronal loop structures. These structures provide spatially coherent magnetic deflections that guide nearby backtraced cosmic-ray trajectories toward the solar disk. In contrast, shadow-off regions tend to be associated with predominantly radial magnetic structures, such as open magnetic fields. However, their interpretation is not unique, as reversing the magnetic polarity of a bundle of coronal loops that would otherwise favor shadow formation can also suppress it. Although probing a larger radial range would be desirable for understanding the full corona, constraints on the low-coronal magnetic fields from solar shadow observations could provide an additional foundation for magnetic-field extrapolation to larger radii.

Another key result is the development of the global shadow map, which provides a visual representation of the global shadow patterns and facilitates direct comparisons with the tangential coronal magnetic fields and photospheric magnetic structures. We anticipate that constructing such a global shadow map may already be feasible with existing daily solar shadow observations. While LHAASO has reported the first daily solar shadow measurements~\cite{2024Innov...500695.}, it would be interesting to see whether HAWC could perform similar observations on somewhat longer timescales, given that its angular resolution approaches $0.2^\circ$ at high energies~\cite{2024ApJ...966...67A}. This representation is particularly useful near solar maximum, when the more complex coronal magnetic fields give rise to richer substructures in the global shadow map, potentially allowing us to identify and constrain the corresponding local magnetic-field structures.

An important question for future work is how much information about 3D coronal magnetic structures can be extracted from observations of the 2D solar shadow. Our results suggest at least two opportunities. First, the area of a local shadow-on region may be related to the lateral extent of the corresponding bundle of coronal loops. Second, the energy dependence of the shadow area may provide information about the height of these structures. The growth or shrinkage of a local shadow region with increasing cosmic-ray energy may encode information about the radial extent of the corresponding magnetic structure. Another crucial quantity is the magnetic-field strength, which directly governs the magnitude of cosmic-ray deflection. While the present work primarily focuses on the connection between shadow morphology and magnetic-field topology, we have not investigated the role of the field strength in this context. Future work will explore how multi-energy shadow observations can jointly constrain the geometry and strength of local coronal magnetic structures, as well as the potential degeneracies between these properties.

Another complication for extracting information about coronal magnetic structures from observational data is that cosmic-ray experiments generally do not distinguish individual nuclear species on an event-by-event basis. Because shadow morphology depends on rigidity rather than energy, contributions from different nuclear species at a given energy may produce a superposition of different shadow morphologies. The impact of cosmic-ray composition on the reconstruction of coronal magnetic fields will be investigated in future work.

Beyond probing the coronal magnetic fields, understanding the detailed morphology of the solar shadow may have further implications. In particular, because both solar cosmic-ray shadow formation~\cite{PhysRev.108.450, 2006AdSpR..38..936A, Zhu:2011rgc, TibetASgamma:2013rjm, Enriquez-Rivera:2015kft, BeckerTjus:2019rqu, KM3NeT:2022pfm, IceCube:2020bsn, Cui:2023gco, 2024ApJ...966...67A, 2024Innov...500695., Xia:2026hxf, 2022cosp...44.1561T, 2019ApJ...872..133A} and solar atmospheric gamma-ray production~\cite{Zhou:2016ljf, Mazziotta:2020uey, Linden:2020lvz, Li:2020gch, 2020MNRAS.491.4852H, Gutierrez:2022mor, Li:2023twp, Ng:2024ksu, 2024ApJ...973..118P, Griffith:2024jjy, Li:2025xxi, Puzzoni:2025hdk, delaTorre:2025llo, 2026ApJ..1002..178D} depend on the propagation of cosmic rays in the coronal magnetic fields, it would be interesting to investigate how the shadow morphology is connected to the spatial distribution of gamma-ray production sites. Furthermore, understanding how local shadow structures collectively affect the depth and displacement of the central shadow deficit may provide new physical insights into the time-integrated shadow properties reported in previous observations. We leave these questions for future work.


\begin{acknowledgments}

We are grateful for helpful discussions with Paolo Desiati, Juan Carlos Diaz-Velez, Tim Linden, Mehr Un~Nisa, and Min Zha.

This work was supported by NASA grant Nos.\ 80NSSC25K7761 and 80NSSC26K1264. J.F.B. was supported by National Science Foundation grant No.\ PHY-2609870. J.F.B. also acknowledges visitor support from the World Research Hub (WRH) Program of Institute of Science Tokyo. Computational resources were provided by the Ohio Supercomputer Center.

The ideas, results, and paper were developed by us.  We used ChatGPT to help with code development and minor proofreading, checking the results ourselves. The authors take full responsibility for all results.

\end{acknowledgments}



\bibliographystyle{apsrev4-2}
\bibliography{bib}

@article{BeckerTjus:2019rqu,
    author = {Becker Tjus, Julia and Desiati, Paolo and D{\"o}pper, Niklas and Fichtner, Horst and Kleimann, Jens and Kroll, Mike and Tenholt, Frederik},
    title = "{Cosmic-ray propagation around the Sun: investigating the influence of the solar magnetic field on the cosmic-ray Sun shadow}",
    eprint = "1903.12638",
    archivePrefix = "arXiv",
    primaryClass = "astro-ph.HE",
    doi = "10.1051/0004-6361/201936306",
    journal = "Astron. Astrophys.",
    volume = "633",
    pages = "A83",
    year = "2020"
}

@ARTICLE{2024Innov...500695.,
       author = {{The LHAASO Collaboration} and {Jiang}, C.~W. and {Yang}, Y.},
        title = "{Monitoring the daily variation of Sun-Earth magnetic fields using galactic cosmic rays}",
      journal = {The Innovation},
         year = 2024,
        month = nov,
       volume = {5},
       number = {6},
          eid = {100695},
        pages = {100695},
          doi = {10.1016/j.xinn.2024.100695},
archivePrefix = {arXiv},
       eprint = {2410.09064},
 primaryClass = {physics.space-ph},
       adsurl = {https://scixplorer.org/abs/2024Innov...500695.}
}

@article{PhysRevD.47.2675,
  title = {Cosmic-ray deficit from the directions of the Moon and the Sun detected with the Tibet air-shower array},
  author = {Amenomori, M. and Cao, Z. and Ding, L. K. and Feng, Z. Y. and Hibino, K. and Hotta, N. and Huang, Q. and Huo, A. X. and Jia, H. Y. and Jiang, G. Z. and others},
  collaboration = {Tibet AS\ensuremath{\gamma} Collaboration},
  journal = {Phys. Rev. D},
  volume = {47},
  issue = {7},
  pages = {2675--2681},
  numpages = {0},
  year = {1993},
  month = {Apr},
  publisher = {American Physical Society},
  doi = {10.1103/PhysRevD.47.2675},
  url = {https://link.aps.org/doi/10.1103/PhysRevD.47.2675}
}

@INPROCEEDINGS{2003ICRC....7.4065X,
       author = {{Xu}, X. and {MILAGRO Collaboration}},
        title = "{The Cosmic Ray Shadows of the Moon and the Sun Detected by the Milagro Gamma Ray Observatory}",
    booktitle = {International Cosmic Ray Conference},
         year = 2003,
       series = {International Cosmic Ray Conference},
       volume = {7},
        month = jul,
        pages = {4065},
       adsurl = {https://ui.adsabs.harvard.edu/abs/2003ICRC....7.4065X}
}

@article{Enriquez-Rivera:2015kft,
    author = "Enriquez-Rivera, Olivia and Lara, Alejandro",
    collaboration = "HAWC",
    title = "{The Galactic cosmic-ray Sun shadow observed by HAWC}",
    eprint = "1508.07351",
    archivePrefix = "arXiv",
    primaryClass = "astro-ph.SR",
    reportNumber = "HAWC-ICRC-2015-0716",
    doi = "10.22323/1.236.0099",
    journal = "PoS",
    volume = "ICRC2015",
    pages = "099",
    year = "2016"
}

@article{IceCube:2020bsn,
    author = "Aartsen, M. G. and others",
    collaboration = "IceCube",
    title = "{Measurements of the time-dependent cosmic-ray Sun shadow with seven years of IceCube data: Comparison with the Solar cycle and magnetic field models}",
    eprint = "2006.16298",
    archivePrefix = "arXiv",
    primaryClass = "astro-ph.HE",
    doi = "10.1103/PhysRevD.103.042005",
    journal = "Phys. Rev. D",
    volume = "103",
    number = "4",
    pages = "042005",
    year = "2021"
}

@article{Henney:2006us,
    author = "Henney, Carl J. and Keller, C. U. and Harvey, J. W.",
    title = "{SOLIS-VSM Solar Vector Magnetograms}",
    eprint = "astro-ph/0612584",
    archivePrefix = "arXiv",
    journal = "ASP Conf. Ser.",
    volume = "358",
    pages = "92",
    year = "2006"
}

@ARTICLE{2009SoPh..260...83L,
       author = {{Leka}, K.~D. and {Barnes}, Graham and {Crouch}, A.~D. and {Metcalf}, Thomas R. and {Gary}, G. Allen and {Jing}, Ju and {Liu}, Y.},
        title = "{Resolving the 180{\textdegree} Ambiguity in Solar Vector Magnetic Field Data: Evaluating the Effects of Noise, Spatial Resolution, and Method Assumptions}",
      journal = {Solar Physics},
         year = 2009,
        month = nov,
       volume = {260},
       number = {1},
        pages = {83-108},
          doi = {10.1007/s11207-009-9440-8},
       adsurl = {https://scixplorer.org/abs/2009SoPh..260...83L}
}

@ARTICLE{2006SoPh..237..267M,
       author = {{Metcalf}, Thomas R. and {Leka}, K.~D. and {Barnes}, Graham and {Lites}, Bruce W. and {Georgoulis}, Manolis K. and {Pevtsov}, A.~A. and {Balasubramaniam}, K.~S. and {Gary}, G. Allen and {Jing}, Ju and {Li}, Jing and et al.},
        title = "{An Overview of Existing Algorithms for Resolving the 180$^{{\textdegree}}$ Ambiguity in Vector Magnetic Fields: Quantitative Tests with Synthetic Data}",
      journal = {Solar Physics},
         year = 2006,
        month = sep,
       volume = {237},
       number = {2},
        pages = {267-296},
          doi = {10.1007/s11207-006-0170-x},
       adsurl = {https://scixplorer.org/abs/2006SoPh..237..267M}
}

@ARTICLE{1994SoPh..155..235M,
       author = {{Metcalf}, Thomas R.},
        title = "{Resolving the 180-degree ambiguity in vector magnetic field measurements: The `minimum' energy solution}",
      journal = {Solar Physics},
         year = 1994,
        month = dec,
       volume = {155},
       number = {2},
        pages = {235-242},
          doi = {10.1007/BF00680593},
       adsurl = {https://scixplorer.org/abs/1994SoPh..155..235M}
}

@ARTICLE{1969SoPh....9..131A,
       author = {{Altschuler}, Martin D. and {Newkirk}, Jr., Gordon},
        title = "{Magnetic Fields and the Structure of the Solar Corona. I: Methods of Calculating Coronal Fields}",
      journal = {Solar Physics},
         year = 1969,
        month = sep,
       volume = {9},
       number = {1},
        pages = {131-149},
          doi = {10.1007/BF00145734},
       adsurl = {https://scixplorer.org/abs/1969SoPh....9..131A}
}

@ARTICLE{1969SoPh....6..442S,
       author = {{Schatten}, Kenneth H. and {Wilcox}, John M. and {Ness}, Norman F.},
        title = "{A model of interplanetary and coronal magnetic fields}",
      journal = {Solar Physics},
         year = 1969,
        month = mar,
       volume = {6},
       number = {3},
        pages = {442-455},
          doi = {10.1007/BF00146478},
       adsurl = {https://scixplorer.org/abs/1969SoPh....6..442S}
}

@ARTICLE{1992ApJ...392..310W,
       author = {{Wang}, Y.-M. and {Sheeley}, Jr., N.~R.},
        title = "{On Potential Field Models of the Solar Corona}",
      journal = {\apj},
         year = 1992,
        month = jun,
       volume = {392},
        pages = {310},
          doi = {10.1086/171430},
       adsurl = {https://scixplorer.org/abs/1992ApJ...392..310W}
}

@ARTICLE{2006ApJ...653.1510R,
       author = {{Riley}, Pete and {Linker}, J.~A. and {Miki{\'c}}, Z. and {Lionello}, R. and {Ledvina}, S.~A. and {Luhmann}, J.~G.},
        title = "{A Comparison between Global Solar Magnetohydrodynamic and Potential Field Source Surface Model Results}",
      journal = {\apj},
         year = 2006,
        month = dec,
       volume = {653},
       number = {2},
        pages = {1510-1516},
          doi = {10.1086/508565},
       adsurl = {https://scixplorer.org/abs/2006ApJ...653.1510R}
}

@ARTICLE{2009ApJ...690..902L,
       author = {{Lionello}, Roberto and {Linker}, Jon A. and {Miki{\'c}}, Zoran},
        title = "{Multispectral Emission of the Sun During the First Whole Sun Month: Magnetohydrodynamic Simulations}",
      journal = {\apj},
         year = 2009,
        month = jan,
       volume = {690},
       number = {1},
        pages = {902-912},
          doi = {10.1088/0004-637X/690/1/902},
       adsurl = {https://scixplorer.org/abs/2009ApJ...690..902L}
}

@ARTICLE{2011SoPh..269..367L,
       author = {{Lee}, C.~O. and {Luhmann}, J.~G. and {Hoeksema}, J.~T. and {Sun}, X. and {Arge}, C.~N. and {de Pater}, I.},
        title = "{Coronal Field Opens at Lower Height During the Solar Cycles 22 and 23 Minimum Periods: IMF Comparison Suggests the Source Surface Should Be Lowered}",
      journal = {Solar Physics},
         year = 2011,
        month = apr,
       volume = {269},
       number = {2},
        pages = {367-388},
          doi = {10.1007/s11207-010-9699-9},
       adsurl = {https://scixplorer.org/abs/2011SoPh..269..367L}
}

@INPROCEEDINGS{2003SPIE.4853..194K,
       author = {{Keller}, Christoph U. and {Harvey}, John W. and {Giampapa}, Mark S.},
        title = "{SOLIS: an innovative suite of synoptic instruments}",
    booktitle = {Innovative Telescopes and Instrumentation for Solar Astrophysics},
         year = 2003,
       editor = {{Keil}, Stephen L. and {Avakyan}, Sergey V.},
       series = {Society of Photo-Optical Instrumentation Engineers (SPIE) Conference Series},
       volume = {4853},
        month = feb,
        pages = {194-204},
          doi = {10.1117/12.460373},
       adsurl = {https://scixplorer.org/abs/2003SPIE.4853..194K}
}

@ARTICLE{2017ApJ...835...63K,
       author = {{Koskela}, J.~S. and {Virtanen}, I.~I. and {Mursula}, K.},
        title = "{Comparing Coronal and Heliospheric Magnetic Fields over Several Solar Cycles}",
      journal = {\apj},
         year = 2017,
        month = jan,
       volume = {835},
       number = {1},
          eid = {63},
        pages = {63},
          doi = {10.3847/1538-4357/835/1/63},
       adsurl = {https://ui.adsabs.harvard.edu/abs/2017ApJ...835...63K}
}

@ARTICLE{2020ApJS..246...23B,
       author = {{Badman}, Samuel T. and {Bale}, Stuart D. and {Mart{\'\i}nez Oliveros}, Juan C. and {Panasenco}, Olga and {Velli}, Marco and {Stansby}, David and {Buitrago-Casas}, Juan C. and {R{\'e}ville}, Victor and {Bonnell}, John W. and {Case}, Anthony W. and et al.},
        title = "{Magnetic Connectivity of the Ecliptic Plane within 0.5 au: Potential Field Source Surface Modeling of the First Parker Solar Probe Encounter}",
      journal = {Astrophys. J. Suppl. Ser.},
         year = 2020,
        month = feb,
       volume = {246},
       number = {2},
          eid = {23},
        pages = {23},
          doi = {10.3847/1538-4365/ab4da7},
archivePrefix = {arXiv},
       eprint = {1912.02244},
 primaryClass = {astro-ph.SR},
       adsurl = {https://scixplorer.org/abs/2020ApJS..246...23B}
}

@ARTICLE{2016ApJ...823...21A,
       author = {{Arden}, William M. and {Norton}, Aimee A. and {Sun}, Xudong and {Zhao}, Xuepu},
        title = "{Comparison of Coronal Extrapolation Methods for Cycle 24 Using HMI Data}",
      journal = {\apj},
         year = 2016,
        month = may,
       volume = {823},
       number = {1},
          eid = {21},
        pages = {21},
          doi = {10.3847/0004-637X/823/1/21},
archivePrefix = {arXiv},
       eprint = {1603.04385},
 primaryClass = {astro-ph.SR},
       adsurl = {https://ui.adsabs.harvard.edu/abs/2016ApJ...823...21A}
}

@ARTICLE{2024SciA...10.1604S,
       author = {{Schad}, Thomas A. and {Petrie}, Gordon and {Kuhn}, Jeffrey and {Fehlmann}, Andre and {Rimmele}, Thomas and {Tritschler}, Alexandra and {Woeger}, Friedrich and {Scholl}, Isabelle and {Williams}, Rebecca and {Harrington}, David and et al.},
        title = "{Mapping the Sun's coronal magnetic field using the Zeeman effect}",
      journal = {Science Advances},
         year = 2024,
        month = sep,
       volume = {10},
       number = {37},
        pages = {eadq1604},
          doi = {10.1126/sciadv.adq1604},
archivePrefix = {arXiv},
       eprint = {2410.21568},
 primaryClass = {astro-ph.SR},
       adsurl = {https://scixplorer.org/abs/2024SciA...10.1604S}
}

@article{Wiegelmann:2008nj,
    author = "Wiegelmann, T.",
    title = "{Nonlinear force-free modeling of the solar coronal magnetic field}",
    eprint = "0801.2902",
    archivePrefix = "arXiv",
    primaryClass = "astro-ph",
    doi = "10.1029/2007JA012432",
    journal = "J. Geophys. Res.",
    volume = "113",
    number = "A3",
    pages = "A03S02",
    year = "2008"
}

@article{Amenomori:2000cq,
    author = "Amenomori, M. and Ayabe, S. and Caidong",
    title = "{A study of the shadowing of galactic cosmic rays by the sun in a quiet phase of solar activity with the tibet air shower array}",
    eprint = "astro-ph/0008159",
    archivePrefix = "arXiv",
    doi = "10.1086/309479",
    journal = "Astrophys. J.",
    volume = "541",
    pages = "1051",
    year = "2000"
}

@ARTICLE{2006AdSpR..38..936A,
       author = {{Amenomori}, M. and {Ayabe}, S. and {Cui}, S.~W. and {Danzengluobu} and {Ding}, L.~K. and {Ding}, X.~H. and {Feng}, C.~F. and {Feng}, Z.~Y. and {Gao}, X.~Y. and {Geng}, Q.~X. and others},
        title = "{Variation of Sun shadow in the Solar Cycle 23 observed with the Tibet air shower array}",
      journal = {Advances in Space Research},
         year = 2006,
        month = jan,
       volume = {38},
       number = {5},
        pages = {936-941},
          doi = {10.1016/j.asr.2006.04.023},
       adsurl = {https://ui.adsabs.harvard.edu/abs/2006AdSpR..38..936A}
}

@article{TibetASgamma:2013rjm,
    author = "Amenomori, M. and others",
    collaboration = "Tibet ASgamma",
    title = "{Probe of the Solar Magnetic Field Using the {\textquotedblleft}Cosmic-Ray Shadow{\textquotedblright} of the Sun}",
    eprint = "1306.3009",
    archivePrefix = "arXiv",
    primaryClass = "astro-ph.SR",
    doi = "10.1103/PhysRevLett.111.011101",
    journal = "Phys. Rev. Lett.",
    volume = "111",
    number = "1",
    pages = "011101",
    year = "2013"
}

@inproceedings{Zhu:2011rgc,
    author = "Zhu, F. R. and Ye, N.",
    title = "{Sun Shadow study in the quiet phase of the solar activity with the ARGO-YBJ experiment}",
    booktitle = "{32nd International Cosmic Ray Conference}",
    doi = "10.7529/ICRC2011/V11/0180",
    volume = "b",
    pages = "158",
    year = "2011"
}

@article{TibetASgamma:1993qfo,
    author = "Amenomori, M. and others",
    collaboration = "Tibet AS gamma",
    title = "{Direct evidence of the interplanetary magnetic field effect on the cosmic ray shadow by the sun}",
    reportNumber = "ICRR-296-93-8",
    doi = "10.1086/187054",
    journal = "Astrophys. J. Lett.",
    volume = "415",
    pages = "L147--L150",
    year = "1993"
}

@inproceedings{Amenomori:1994aop,
    author = "Amenomori, M. and others",
    title = "{Shadowing of cosmic rays by the Sun near maximum or at the decreasing phase of Solar activity}",
    booktitle = "{International Symposium on Cosmic Ray Physics in Tibet}",
    publisher = "Tibet University",
    address = "Lhasa",
    pages = "189--198",
    year = "1994"
}

@article{Cui:2023gco,
    author = "Cui, Ming-Yang",
    collaboration = "LHAASO",
    title = "{Observations of cosmic-ray Sun shadow with LHAASO-WCDA}",
    doi = "10.22323/1.444.0270",
    journal = "PoS",
    volume = "ICRC2023",
    pages = "270",
    year = "2023"
}

@ARTICLE{2024ApJ...966...67A,
       author = {{Alfaro}, R. and {Alvarez}, C. and {Arteaga-Vel{\'a}zquez}, J.~C. and {Arunbabu}, K.~P. and {Avila Rojas}, D. and {Babu}, R. and {Belmont-Moreno}, E. and {Caballero-Mora}, K.~S. and {Capistr{\'a}n}, T. and {Carrami{\~n}ana}, A. and others},
        title = "{Exploring the Coronal Magnetic Field with Galactic Cosmic Rays: The Sun Shadow Observed by HAWC}",
      journal = {\apj},
         year = 2024,
        month = may,
       volume = {966},
       number = {1},
          eid = {67},
        pages = {67},
          doi = {10.3847/1538-4357/ad3208},
       adsurl = {https://ui.adsabs.harvard.edu/abs/2024ApJ...966...67A}
}

@article{Stansby2020, doi = {10.21105/joss.02732}, url = {https://doi.org/10.21105/joss.02732}, year = {2020}, publisher = {The Open Journal}, volume = {5}, number = {54}, pages = {2732}, author = {Stansby, David and Yeates, Anthony and Badman, Samuel T.}, title = {pfsspy: A Python package for potential field source surface modelling}, journal = {Journal of Open Source Software} }

@misc{JSOClookdata,
    title = {Joint Science Operations Center LookData},
    url = {http://jsoc.stanford.edu/ajax/lookdata.html}
}

@article{ANTARES:2020yqn,
    author = "Albert, A. and others",
    collaboration = "ANTARES",
    title = "{Observation of the cosmic ray shadow of the Sun with the ANTARES neutrino telescope}",
    eprint = "2007.00931",
    archivePrefix = "arXiv",
    primaryClass = "astro-ph.HE",
    doi = "10.1103/PhysRevD.102.122007",
    journal = "Phys. Rev. D",
    volume = "102",
    number = "12",
    pages = "122007",
    year = "2020"
}

@inproceedings{Simkova:2025nlj,
    author = "{\v{S}}imkov{\'a}, Katar{\'\i}na",
    title = "{Observation of the Shadows of the Moon and Sun Using the Pierre Auger Observatory at an Average Energy of $7\times10^{17}\,$eV}",
    booktitle = "{39th International Cosmic Ray Conference}",
    eprint = "2507.08582",
    archivePrefix = "arXiv",
    primaryClass = "astro-ph.HE",
    reportNumber = "PoS(ICRC2025)398, PoS-ICRC2025-398",
    month = "7",
    year = "2025"
}

@ARTICLE{1995JGR...100...19Z,
       author = {{Zhao}, Xuepu and {Hoeksema}, J. Todd},
        title = "{Prediction of the interplanetary magnetic field strength.}",
      journal = {Journal of Geophysical Research},
         year = 1995,
        month = jan,
       volume = {100},
       number = {A1},
        pages = {19-33},
          doi = {10.1029/94JA02266},
       adsurl = {https://ui.adsabs.harvard.edu/abs/1995JGR...100...19Z}
}

@article{Li:2025xxi,
    author = "Li, Jung-Tsung and Asgari-Targhi, Mahboubeh and Beacom, John F. and Peter, Annika H. G.",
    title = "{Convection-driven Multiscale Magnetic Fields Determine the Observed Solar Disk Gamma Rays}",
    eprint = "2508.14154",
    archivePrefix = "arXiv",
    primaryClass = "astro-ph.HE",
    doi = "10.3847/1538-4357/ae3561",
    journal = "Astrophys. J.",
    volume = "998",
    number = "1",
    pages = "180",
    year = "2026"
}

@ARTICLE{1999PhPl....6.2217M,
       author = {{Miki{\'c}}, Zoran and {Linker}, Jon A. and {Schnack}, Dalton D. and {Lionello}, Roberto and {Tarditi}, Alfonso},
        title = "{Magnetohydrodynamic modeling of the global solar corona}",
      journal = {Physics of Plasmas},
         year = 1999,
        month = may,
       volume = {6},
       number = {5},
        pages = {2217-2224},
          doi = {10.1063/1.873474},
       adsurl = {https://ui.adsabs.harvard.edu/abs/1999PhPl....6.2217M}
}

@ARTICLE{1999JGR...104.9809L,
       author = {{Linker}, J.~A. and {Miki{\'c}}, Z. and {Biesecker}, D.~A. and {Forsyth}, R.~J. and {Gibson}, S.~E. and {Lazarus}, A.~J. and {Lecinski}, A. and {Riley}, P. and {Szabo}, A. and {Thompson}, B.~J.},
        title = "{Magnetohydrodynamic modeling of the solar corona during Whole Sun Month}",
      journal = {Journal of Geophysical Research},
         year = 1999,
        month = may,
       volume = {104},
       number = {A5},
        pages = {9809-9830},
          doi = {10.1029/1998JA900159},
       adsurl = {https://ui.adsabs.harvard.edu/abs/1999JGR...104.9809L}
}

@ARTICLE{2001JGR...10615889R,
       author = {{Riley}, Pete and {Linker}, J.~A. and {Miki{\'c}}, Z.},
        title = "{An empirically-driven global MHD model of the solar corona and inner heliosphere}",
      journal = {Journal of Geophysical Research},
         year = 2001,
        month = aug,
       volume = {106},
       number = {A8},
        pages = {15889-15902},
          doi = {10.1029/2000JA000121},
       adsurl = {https://ui.adsabs.harvard.edu/abs/2001JGR...10615889R}
}

@ARTICLE{2021Natur.594...33C,
       author = {{Cao}, Zhen and {Aharonian}, F.~A. and {An}, Q. and {Axikegu}, L.~X., Bai and {Bai}, Y.~X. and {Bao}, Y.~W. and {Bastieri}, D. and {Bi}, X.~J. and {Bi}, Y.~J. and {Cai}, H. and others},
        title = "{Ultrahigh-energy photons up to 1.4 petaelectronvolts from 12 {\ensuremath{\gamma}}-ray Galactic sources}",
      journal = {\nat},
         year = 2021,
        month = jun,
       volume = {594},
       number = {7861},
        pages = {33-36},
          doi = {10.1038/s41586-021-03498-z},
       adsurl = {https://ui.adsabs.harvard.edu/abs/2021Natur.594...33C}
}

@article{LHAASO:2024knt,
    author = "Cao, Zhen and others",
    collaboration = "LHAASO",
    title = "{Measurements of All-Particle Energy Spectrum and Mean Logarithmic Mass of Cosmic Rays from 0.3 to 30~PeV with LHAASO-KM2A}",
    eprint = "2403.10010",
    archivePrefix = "arXiv",
    primaryClass = "astro-ph.HE",
    doi = "10.1103/PhysRevLett.132.131002",
    journal = "Phys. Rev. Lett.",
    volume = "132",
    number = "13",
    pages = "131002",
    year = "2024"
}

@article{LHAASO:2024kbg,
    author = "Cao, Zhen and others",
    collaboration = "LHAASO",
    title = "{Data quality control system and long-term performance monitor of LHAASO-KM2A}",
    eprint = "2405.11826",
    archivePrefix = "arXiv",
    primaryClass = "astro-ph.IM",
    doi = "10.1016/j.astropartphys.2024.103029",
    journal = "Astropart. Phys.",
    volume = "164",
    pages = "103029",
    year = "2025"
}

@article{LHAASO:2019qtb,
    author = "Addazi, Andrea and others",
    collaboration = "LHAASO",
    title = "{The Large High Altitude Air Shower Observatory (LHAASO) Science Book (2021 Edition)}",
    eprint = "1905.02773",
    archivePrefix = "arXiv",
    primaryClass = "astro-ph.HE",
    journal = "Chin. Phys. C",
    volume = "46",
    pages = "035001--035007",
    year = "2022"
}

@article{LHAASO:2019qwt,
    author = "Zhen, Cao and others",
    collaboration = "LHAASO",
    title = "{Introduction to Large High Altitude Air Shower Observatory (LHAASO)}",
    doi = "10.1016/j.chinastron.2019.11.001",
    journal = "Chin. Astron. Astrophys.",
    volume = "43",
    pages = "457--478",
    year = "2019"
}

@ARTICLE{2021ChPhC..45h5002A,
       author = {{Aharonian}, F. and {An}, Q. and {Axikegu} and {Bai}, L.~X. and {Bai}, Y.~X. and {Bao}, Y.~W. and {Bastieri}, D. and {Bi}, X.~J. and {Bi}, Y.~J. and {Cai}, H. and et al.},
        title = "{Performance of LHAASO-WCDA and observation of the Crab Nebula as a standard candle}",
      journal = {Chinese Physics C},
         year = 2021,
        month = aug,
       volume = {45},
       number = {8},
          eid = {085002},
        pages = {085002},
          doi = {10.1088/1674-1137/ac041b},
       adsurl = {https://scixplorer.org/abs/2021ChPhC..45h5002A}
}

@ARTICLE{2006RPPh...69..563S,
       author = {{Solanki}, Sami K. and {Inhester}, Bernd and {Sch{\"u}ssler}, Manfred},
        title = "{The solar magnetic field}",
      journal = {Reports on Progress in Physics},
         year = 2006,
        month = mar,
       volume = {69},
       number = {3},
        pages = {563-668},
          doi = {10.1088/0034-4885/69/3/R02},
archivePrefix = {arXiv},
       eprint = {1008.0771},
 primaryClass = {astro-ph.SR},
       adsurl = {https://scixplorer.org/abs/2006RPPh...69..563S}
}

@ARTICLE{2000CAS....34.....S,
       author = {{Schrijver}, C.~J. and {Zwaan}, C.},
        title = "{Solar and stellar magnetic activity.}",
      journal = {Cambridge Astrophysics Series},
         year = 2000,
        month = jan,
       volume = {34},
       adsurl = {https://scixplorer.org/abs/2000CAS....34.....S}
}

@ARTICLE{2012LRSP....9....6M,
       author = {{Mackay}, Duncan H. and {Yeates}, Anthony R.},
        title = "{The Sun's Global Photospheric and Coronal Magnetic Fields: Observations and Models}",
      journal = {Living Reviews in Solar Physics},
         year = 2012,
        month = dec,
       volume = {9},
       number = {1},
          eid = {6},
        pages = {6},
          doi = {10.12942/lrsp-2012-6},
archivePrefix = {arXiv},
       eprint = {1211.6545},
 primaryClass = {astro-ph.SR},
       adsurl = {https://scixplorer.org/abs/2012LRSP....9....6M}
}

@ARTICLE{2012LRSP....9....1R,
       author = {{Reiners}, Ansgar},
        title = "{Observations of Cool-Star Magnetic Fields}",
      journal = {Living Reviews in Solar Physics},
         year = 2012,
        month = dec,
       volume = {9},
       number = {1},
          eid = {1},
        pages = {1},
          doi = {10.12942/lrsp-2012-1},
archivePrefix = {arXiv},
       eprint = {1203.0241},
 primaryClass = {astro-ph.SR},
       adsurl = {https://scixplorer.org/abs/2012LRSP....9....1R}
}

@ARTICLE{2014A&ARv..22...78W,
       author = {{Wiegelmann}, Thomas and {Thalmann}, Julia K. and {Solanki}, Sami K.},
        title = "{The magnetic field in the solar atmosphere}",
      journal = {Astronomy and Astrophysics Review},
         year = 2014,
        month = nov,
       volume = {22},
          eid = {78},
        pages = {78},
          doi = {10.1007/s00159-014-0078-7},
archivePrefix = {arXiv},
       eprint = {1410.4214},
 primaryClass = {astro-ph.SR},
       adsurl = {https://scixplorer.org/abs/2014A&ARv..22...78W}
}

@article{Klimchuk:2005nx,
    author = "Klimchuk, James A.",
    title = "{On solving the coronal heating problem}",
    eprint = "astro-ph/0511841",
    archivePrefix = "arXiv",
    doi = "10.1007/s11207-006-0055-z",
    journal = "Solar Phys.",
    volume = "234",
    pages = "41",
    year = "2006"
}

@ARTICLE{2013LRSP...10....3P,
       author = {{Potgieter}, Marius S.},
        title = "{Solar Modulation of Cosmic Rays}",
      journal = {Living Reviews in Solar Physics},
         year = 2013,
        month = dec,
       volume = {10},
       number = {1},
          eid = {3},
        pages = {3},
          doi = {10.12942/lrsp-2013-3},
archivePrefix = {arXiv},
       eprint = {1306.4421},
 primaryClass = {physics.space-ph},
       adsurl = {https://scixplorer.org/abs/2013LRSP...10....3P}
}

@ARTICLE{2013LRSP...10....5O,
       author = {{Owens}, Mathew J. and {Forsyth}, Robert J.},
        title = "{The Heliospheric Magnetic Field}",
      journal = {Living Reviews in Solar Physics},
         year = 2013,
        month = dec,
       volume = {10},
       number = {1},
          eid = {5},
        pages = {5},
          doi = {10.12942/lrsp-2013-5},
       adsurl = {https://ui.adsabs.harvard.edu/abs/2013LRSP...10....5O}
}

@ARTICLE{2021LRSP...18....4T,
       author = {{Temmer}, Manuela},
        title = "{Space weather: the solar perspective: An update to Schwenn (2006)}",
      journal = {Living Reviews in Solar Physics},
         year = 2021,
        month = dec,
       volume = {18},
       number = {1},
          eid = {4},
        pages = {4},
          doi = {10.1007/s41116-021-00030-3},
archivePrefix = {arXiv},
       eprint = {2104.04261},
 primaryClass = {astro-ph.SR},
       adsurl = {https://scixplorer.org/abs/2021LRSP...18....4T}
}

@ARTICLE{2012SoPh..275..229S,
       author = {{Schou}, J. and {Scherrer}, P.~H. and {Bush}, R.~I. and {Wachter}, R. and {Couvidat}, S. and {Rabello-Soares}, M.~C. and {Bogart}, R.~S. and {Hoeksema}, J.~T. and {Liu}, Y. and {Duvall}, T.~L. and others},
        title = "{Design and Ground Calibration of the Helioseismic and Magnetic Imager (HMI) Instrument on the Solar Dynamics Observatory (SDO)}",
      journal = {Solar Physics},
         year = 2012,
        month = jan,
       volume = {275},
       number = {1-2},
        pages = {229-259},
          doi = {10.1007/s11207-011-9842-2},
       adsurl = {https://ui.adsabs.harvard.edu/abs/2012SoPh..275..229S}
}

@ARTICLE{2014SoPh..289.3483H,
       author = {{Hoeksema}, J. Todd and {Liu}, Yang and {Hayashi}, Keiji and {Sun}, Xudong and {Schou}, Jesper and {Couvidat}, Sebastien and {Norton}, Aimee and {Bobra}, Monica and {Centeno}, Rebecca and {Leka}, K.~D. and et al.},
        title = "{The Helioseismic and Magnetic Imager (HMI) Vector Magnetic Field Pipeline: Overview and Performance}",
      journal = {Solar Physics},
         year = 2014,
        month = sep,
       volume = {289},
       number = {9},
        pages = {3483-3530},
          doi = {10.1007/s11207-014-0516-8},
archivePrefix = {arXiv},
       eprint = {1404.1881},
 primaryClass = {astro-ph.SR},
       adsurl = {https://scixplorer.org/abs/2014SoPh..289.3483H}
}

@ARTICLE{2020SoPh..295..172R,
       author = {{Rimmele}, Thomas R. and {Warner}, Mark and {Keil}, Stephen L. and {Goode}, Philip R. and {Kn{\"o}lker}, Michael and {Kuhn}, Jeffrey R. and {Rosner}, Robert R. and {McMullin}, Joseph P. and {Casini}, Roberto and {Lin}, Haosheng and others},
        title = "{The Daniel K. Inouye Solar Telescope - Observatory Overview}",
      journal = {Solar Physics},
         year = 2020,
        month = dec,
       volume = {295},
       number = {12},
          eid = {172},
        pages = {172},
          doi = {10.1007/s11207-020-01736-7},
       adsurl = {https://ui.adsabs.harvard.edu/abs/2020SoPh..295..172R}
}

@ARTICLE{2021SoPh..296...70R,
       author = {{Rast}, Mark P. and {Bello Gonz{\'a}lez}, Nazaret and {Bellot Rubio}, Luis and {Cao}, Wenda and {Cauzzi}, Gianna and {Deluca}, Edward and {de Pontieu}, Bart and {Fletcher}, Lyndsay and {Gibson}, Sarah E. and {Judge}, Philip G. and et al.},
        title = "{Critical Science Plan for the Daniel K. Inouye Solar Telescope (DKIST)}",
      journal = {Solar Physics},
         year = 2021,
        month = apr,
       volume = {296},
       number = {4},
          eid = {70},
        pages = {70},
          doi = {10.1007/s11207-021-01789-2},
archivePrefix = {arXiv},
       eprint = {2008.08203},
 primaryClass = {astro-ph.SR},
       adsurl = {https://scixplorer.org/abs/2021SoPh..296...70R}
}

@ARTICLE{2012SoPh..275..207S,
       author = {{Scherrer}, P.~H. and {Schou}, J. and {Bush}, R.~I. and {Kosovichev}, A.~G. and {Bogart}, R.~S. and {Hoeksema}, J.~T. and {Liu}, Y. and {Duvall}, T.~L. and {Zhao}, J. and {Title}, A.~M. and others},
        title = "{The Helioseismic and Magnetic Imager (HMI) Investigation for the Solar Dynamics Observatory (SDO)}",
      journal = {Solar Physics},
         year = 2012,
        month = jan,
       volume = {275},
       number = {1-2},
        pages = {207-227},
          doi = {10.1007/s11207-011-9834-2},
       adsurl = {https://ui.adsabs.harvard.edu/abs/2012SoPh..275..207S}
}

@article{PhysRev.108.450,
  title = {Arrival Directions of Cosmic-Ray Air Showers from the Northern Sky},
  author = {Clark, George W.},
  journal = {Phys. Rev.},
  volume = {108},
  issue = {2},
  pages = {450--457},
  numpages = {0},
  year = {1957},
  month = {Oct},
  publisher = {American Physical Society},
  doi = {10.1103/PhysRev.108.450},
  url = {https://link.aps.org/doi/10.1103/PhysRev.108.450}
}

@article{Xia:2026hxf,
    author = "Xia, Jie and Cui, Ming-Yang and Yuan, Qiang and Zhang, Yi and Shi, Guang-Lu and Feng, Li",
    title = "{Simulation study of the cosmic ray Sun shadow with a time-dependent solar magnetic field model}",
    eprint = "2605.16898",
    archivePrefix = "arXiv",
    primaryClass = "astro-ph.HE",
    doi = "10.1103/k9xw-2t33",
    journal = "Phys. Rev. D",
    volume = "113",
    number = "12",
    pages = "123029",
    year = "2026"
}

@ARTICLE{2019ApJ...872..133A,
       author = {{Aartsen}, M.~G. and {Ackermann}, M. and {Adams}, J. and {Aguilar}, J.~A. and {Ahlers}, M. and {Ahrens}, M. and {Altmann}, D. and {Andeen}, K. and {Anderson}, T. and {Ansseau}, I. and others},
        title = "{Detection of the Temporal Variation of the Sun's Cosmic Ray Shadow with the IceCube Detector}",
      journal = {\apj},
         year = 2019,
        month = feb,
       volume = {872},
       number = {2},
          eid = {133},
        pages = {133},
          doi = {10.3847/1538-4357/aaffd1},
archivePrefix = {arXiv},
       eprint = {1811.02015},
 primaryClass = {astro-ph.HE},
       adsurl = {https://ui.adsabs.harvard.edu/abs/2019ApJ...872..133A}
}

@INPROCEEDINGS{2022cosp...44.1561T,
       author = {{Takita}, Masato},
        title = "{The solar magnetic field and the sun shadow in high-energy cosmic rays observed by the Tibet ASgamma experiment}",
    booktitle = {44th COSPAR Scientific Assembly. Held 16-24 July},
         year = 2022,
       volume = {44},
        month = jul,
        pages = {1561},
       adsurl = {https://ui.adsabs.harvard.edu/abs/2022cosp...44.1561T}
}

@article{TibetASg:2018tso,
    author = "Amenomori, M. and others",
    collaboration = "Tibet AS{\ensuremath{\gamma}}",
    title = "{Influence of Earth-directed Coronal Mass Ejections on the Sun{\textquoteright}s Shadow Observed by the Tibet-III Air Shower Array}",
    eprint = "1806.03387",
    archivePrefix = "arXiv",
    primaryClass = "astro-ph.HE",
    doi = "10.3847/1538-4357/aac2e6",
    journal = "Astrophys. J.",
    volume = "860",
    number = "1",
    pages = "13",
    year = "2018"
}

@article{KM3NeT:2022pfm,
    author = "Aiello, S. and others",
    collaboration = "KM3NeT",
    title = "{First observation of the cosmic ray shadow of the Moon and the Sun with KM3NeT/ORCA}",
    eprint = "2211.08977",
    archivePrefix = "arXiv",
    primaryClass = "astro-ph.IM",
    doi = "10.1140/epjc/s10052-023-11401-5",
    journal = "Eur. Phys. J. C",
    volume = "83",
    number = "4",
    pages = "344",
    year = "2023"
}

@ARTICLE{2014AdSpR..53.1015S,
       author = {{Strauss}, R.~D. and {Potgieter}, M.~S.},
        title = "{Where does the heliospheric modulation of galactic cosmic rays start?}",
      journal = {Advances in Space Research},
         year = 2014,
        month = apr,
       volume = {53},
       number = {7},
        pages = {1015-1023},
          doi = {10.1016/j.asr.2014.01.004},
       adsurl = {https://ui.adsabs.harvard.edu/abs/2014AdSpR..53.1015S}
}

@ARTICLE{2022SSRv..218...33E,
       author = {{Engelbrecht}, N. Eugene and {Effenberger}, F. and {Florinski}, V. and {Potgieter}, M.~S. and {Ruffolo}, D. and {Chhiber}, R. and {Usmanov}, A.~V. and {Rankin}, J.~S. and {Els}, P.~L.},
        title = "{Theory of Cosmic Ray Transport in the Heliosphere}",
      journal = {Space Science Reviews},
         year = 2022,
        month = jun,
       volume = {218},
       number = {4},
          eid = {33},
        pages = {33},
          doi = {10.1007/s11214-022-00896-1},
       adsurl = {https://ui.adsabs.harvard.edu/abs/2022SSRv..218...33E}
}

@ARTICLE{2006SSRv..127..117H,
       author = {{Heber}, B. and {Potgieter}, M.~S.},
        title = "{Cosmic Rays at High Heliolatitudes}",
      journal = {Space Science Reviews},
         year = 2006,
        month = dec,
       volume = {127},
       number = {1-4},
        pages = {117-194},
          doi = {10.1007/s11214-006-9085-y},
       adsurl = {https://ui.adsabs.harvard.edu/abs/2006SSRv..127..117H}
}

@article{Rankin:2022poh,
    author = "Rankin, Jamie S. and Bindi, Veronica and Bykov, Andrei M. and Cummings, Alan C. and Della Torre, Stefano and Florinski, Vladimir and Heber, Bernd and Potgieter, Marius S. and Stone, Edward C. and Zhang, Ming",
    title = "{Galactic Cosmic Rays Throughout the Heliosphere and in the Very Local Interstellar Medium}",
    doi = "10.1007/s11214-022-00912-4",
    journal = "Space Sci. Rev.",
    volume = "218",
    number = "5",
    pages = "42",
    year = "2022"
}

@article{Li:2022zio,
    author = "Li, Jung-Tsung and Beacom, John F. and Peter, Annika H. G.",
    title = "{Galactic Cosmic-Ray Propagation in the Inner Heliosphere: Improved Force-field Model}",
    eprint = "2206.14815",
    archivePrefix = "arXiv",
    primaryClass = "astro-ph.SR",
    doi = "10.3847/1538-4357/ac8cf3",
    journal = "Astrophys. J.",
    volume = "937",
    pages = "27",
    year = "2022"
}

@article{Bartoli:2011qe,
    author = "Bartoli, B. and others",
    title = "{Observation of the Cosmic Ray Moon shadowing effect with ARGO-YBJ}",
    eprint = "1107.4887",
    archivePrefix = "arXiv",
    primaryClass = "astro-ph.HE",
    doi = "10.1103/PhysRevD.84.022003",
    journal = "Phys. Rev. D",
    volume = "84",
    pages = "022003",
    year = "2011"
}

@article{IceCube:2013uto,
    author = "Aartsen, M. G. and others",
    collaboration = "IceCube",
    title = "{Observation of the cosmic-ray shadow of the Moon with IceCube}",
    eprint = "1305.6811",
    archivePrefix = "arXiv",
    primaryClass = "astro-ph.HE",
    doi = "10.1103/PhysRevD.89.102004",
    journal = "Phys. Rev. D",
    volume = "89",
    number = "10",
    pages = "102004",
    year = "2014"
}

@article{HAWC:2018ffu,
    author = "Abeysekara, A. U. and others",
    collaboration = "HAWC",
    title = "{Constraining the $\bar{p}/p$ ratio in TeV cosmic rays with observations of the Moon shadow by HAWC}",
    eprint = "1802.08913",
    archivePrefix = "arXiv",
    primaryClass = "astro-ph.HE",
    doi = "10.1103/PhysRevD.97.102005",
    journal = "Phys. Rev. D",
    volume = "97",
    number = "10",
    pages = "102005",
    year = "2018"
}

@article{Cao:2025nfo,
    author = "Cao, Zhen and others",
    title = "{Energy calibration of LHAASO-KM2A using the cosmic ray Moon shadow}",
    eprint = "2510.12649",
    archivePrefix = "arXiv",
    primaryClass = "astro-ph.HE",
    doi = "10.1103/gc7n-ypqw",
    journal = "Phys. Rev. D",
    volume = "112",
    number = "12",
    pages = "123051",
    year = "2025"
}

@inproceedings{Consolandi:2016fhd,
    author = "Consolandi, Cristina",
    collaboration = "AMS",
    title = "{Precision Measurement of the Proton Flux in Primary Cosmic Rays from 1 GV to 1.8 TV with the Alpha Magnetic Spectrometer on the International Space Station}",
    booktitle = "{25th European Cosmic Ray Symposium}",
    eprint = "1612.08562",
    archivePrefix = "arXiv",
    primaryClass = "astro-ph.HE",
    month = "12",
    year = "2016"
}

@article{DAMPE:2019gys,
    author = "An, Q. and others",
    collaboration = "DAMPE",
    title = "{Measurement of the cosmic-ray proton spectrum from 40 GeV to 100 TeV with the DAMPE satellite}",
    eprint = "1909.12860",
    archivePrefix = "arXiv",
    primaryClass = "astro-ph.HE",
    doi = "10.1126/sciadv.aax3793",
    journal = "Sci. Adv.",
    volume = "5",
    number = "9",
    pages = "eaax3793",
    year = "2019"
}

@article{CALET:2022vro,
    author = "Adriani, O. and others",
    collaboration = "CALET",
    title = "{Observation of Spectral Structures in the Flux of Cosmic-Ray Protons from 50~GeV to 60~TeV with the Calorimetric Electron Telescope on the International Space Station}",
    eprint = "2209.01302",
    archivePrefix = "arXiv",
    primaryClass = "astro-ph.HE",
    doi = "10.1103/PhysRevLett.129.101102",
    journal = "Phys. Rev. Lett.",
    volume = "129",
    number = "10",
    pages = "101102",
    year = "2022"
}

@article{DAMPE:2023pjt,
    author = "Alemanno, F. and others",
    collaboration = "DAMPE, (DAMPE Collaboration)*",
    title = "{Measurement of the cosmic p+He energy spectrum from 50~GeV to 0.5~PeV with the DAMPE space mission}",
    eprint = "2304.00137",
    archivePrefix = "arXiv",
    primaryClass = "astro-ph.HE",
    doi = "10.1103/PhysRevD.109.L121101",
    journal = "Phys. Rev. D",
    volume = "109",
    number = "12",
    pages = "L121101",
    year = "2024"
}

@ARTICLE{1991ApJ...382..652S,
       author = {{Seckel}, D. and {Stanev}, Todor and {Gaisser}, T.~K.},
        title = "{Signatures of Cosmic-Ray Interactions on the Solar Surface}",
      journal = {\apj},
         year = 1991,
        month = dec,
       volume = {382},
        pages = {652},
          doi = {10.1086/170753},
       adsurl = {https://scixplorer.org/abs/1991ApJ...382..652S}
}

@article{Zhou:2016ljf,
    author = "Zhou, Bei and Ng, Kenny C. Y. and Beacom, John F. and Peter, Annika H. G.",
    title = "{TeV Solar Gamma Rays From Cosmic-Ray Interactions}",
    eprint = "1612.02420",
    archivePrefix = "arXiv",
    primaryClass = "astro-ph.HE",
    doi = "10.1103/PhysRevD.96.023015",
    journal = "Phys. Rev. D",
    volume = "96",
    number = "2",
    pages = "023015",
    year = "2017"
}

@article{Li:2023twp,
    author = "Li, Jung-Tsung and Beacom, John F. and Griffith, Spencer and Peter, Annika H. G.",
    title = "{Small-scale Magnetic Fields Are Critical to Shaping Solar Gamma-Ray Emission}",
    eprint = "2307.08728",
    archivePrefix = "arXiv",
    primaryClass = "astro-ph.HE",
    doi = "10.3847/1538-4357/ad158f",
    journal = "Astrophys. J.",
    volume = "961",
    number = "2",
    pages = "167",
    year = "2024"
}

@ARTICLE{2011ApJ...734..116A,
       author = {{Abdo}, A.~A. and {Ackermann}, M. and {Ajello}, M. and {Baldini}, L. and {Ballet}, J. and {Barbiellini}, G. and {Bastieri}, D. and {Bechtol}, K. and {Bellazzini}, R. and {Berenji}, B. and et al.},
        title = "{Fermi Large Area Telescope Observations of Two Gamma-Ray Emission Components from the Quiescent Sun}",
      journal = {\apj},
         year = 2011,
        month = jun,
       volume = {734},
       number = {2},
          eid = {116},
        pages = {116},
          doi = {10.1088/0004-637X/734/2/116},
archivePrefix = {arXiv},
       eprint = {1104.2093},
 primaryClass = {astro-ph.HE},
       adsurl = {https://scixplorer.org/abs/2011ApJ...734..116A}
}

@article{Ng:2015gya,
    author = "Ng, Kenny C. Y. and Beacom, John F. and Peter, Annika H. G. and Rott, Carsten",
    title = "{First Observation of Time Variation in the Solar-Disk Gamma-Ray Flux with Fermi}",
    eprint = "1508.06276",
    archivePrefix = "arXiv",
    primaryClass = "astro-ph.HE",
    doi = "10.1103/PhysRevD.94.023004",
    journal = "Phys. Rev. D",
    volume = "94",
    number = "2",
    pages = "023004",
    year = "2016"
}

@article{Tang:2018wqp,
    author = "Tang, Qing-Wen and Ng, Kenny C. Y. and Linden, Tim and Zhou, Bei and Beacom, John F. and Peter, Annika H. G.",
    title = "{Unexpected dip in the solar gamma-ray spectrum}",
    eprint = "1804.06846",
    archivePrefix = "arXiv",
    primaryClass = "astro-ph.HE",
    doi = "10.1103/PhysRevD.98.063019",
    journal = "Phys. Rev. D",
    volume = "98",
    number = "6",
    pages = "063019",
    year = "2018"
}

@article{Linden:2020lvz,
    author = "Linden, Tim and Beacom, John F. and Peter, Annika H. G. and Buckman, Benjamin J. and Zhou, Bei and Zhu, Guanying",
    title = "{First observations of solar disk gamma rays over a full solar cycle}",
    eprint = "2012.04654",
    archivePrefix = "arXiv",
    primaryClass = "astro-ph.HE",
    doi = "10.1103/PhysRevD.105.063013",
    journal = "Phys. Rev. D",
    volume = "105",
    number = "6",
    pages = "063013",
    year = "2022"
}

@article{HAWC:2022khj,
    author = "Albert, A. and others",
    collaboration = "HAWC",
    title = "{Discovery of Gamma Rays from the Quiescent Sun with HAWC}",
    eprint = "2212.00815",
    archivePrefix = "arXiv",
    primaryClass = "astro-ph.HE",
    doi = "10.1103/PhysRevLett.131.051201",
    journal = "Phys. Rev. Lett.",
    volume = "131",
    number = "5",
    pages = "051201",
    year = "2023"
}

@article{Arsioli:2024scu,
    author = "Arsioli, Bruno and Orlando, Elena",
    title = "{Yet Another Sunshine Mystery: Unexpected Asymmetry in GeV Emission from the Solar Disk}",
    eprint = "2401.03466",
    archivePrefix = "arXiv",
    primaryClass = "astro-ph.HE",
    doi = "10.3847/1538-4357/ad1bd2",
    journal = "Astrophys. J.",
    volume = "962",
    number = "1",
    pages = "52",
    year = "2024"
}

@article{Li:2020gch,
    author = "Li, Zhe and Ng, Kenny C. Y. and Chen, Songzhan and Nan, Yuncheng and He, Huihai",
    title = "{Simulating gamma-ray production from cosmic rays interacting with the solar atmosphere in the presence of coronal magnetic fields*}",
    eprint = "2009.03888",
    archivePrefix = "arXiv",
    primaryClass = "astro-ph.HE",
    doi = "10.1088/1674-1137/ad1cda",
    journal = "Chin. Phys. C",
    volume = "48",
    number = "4",
    pages = "045101",
    year = "2024"
}

@article{Mazziotta:2020uey,
    author = "Mazziotta, M. N. and De La Torre Luque, P. and Di Venere, L. and Fass{\`o}, A. and Ferrari, A. and Loparco, F. and Sala, P. R. and Serini, D.",
    title = "{Cosmic-ray interactions with the Sun using the FLUKA code}",
    eprint = "2001.09933",
    archivePrefix = "arXiv",
    primaryClass = "astro-ph.HE",
    doi = "10.1103/PhysRevD.101.083011",
    journal = "Phys. Rev. D",
    volume = "101",
    number = "8",
    pages = "083011",
    year = "2020"
}

@ARTICLE{2020MNRAS.491.4852H,
       author = {{Hudson}, Hugh S. and {MacKinnon}, Alec and {Szydlarski}, Mikolaj and {Carlsson}, Mats},
        title = "{Cosmic ray interactions in the solar atmosphere}",
      journal = {Mon. Not. R. Astron. Soc.},
         year = 2020,
        month = feb,
       volume = {491},
       number = {4},
        pages = {4852-4856},
          doi = {10.1093/mnras/stz3373},
archivePrefix = {arXiv},
       eprint = {1910.01186},
 primaryClass = {astro-ph.SR},
       adsurl = {https://scixplorer.org/abs/2020MNRAS.491.4852H}
}

@article{Gutierrez:2022mor,
    author = "Guti{\'e}rrez, Miguel and Masip, Manuel and Mu{\~n}oz, Sergio",
    title = "{The Solar Disk at High Energies}",
    eprint = "2206.00964",
    archivePrefix = "arXiv",
    primaryClass = "astro-ph.HE",
    doi = "10.3847/1538-4357/aca020",
    journal = "Astrophys. J.",
    volume = "941",
    number = "1",
    pages = "86",
    year = "2022"
}

@article{Ng:2024ksu,
    author = "Ng, Kenny C. Y. and Hillier, Andrew and Ando, Shin'ichiro",
    title = "{TeV Solar Gamma Rays as a Probe for the Solar Internetwork Magnetic Fields}",
    eprint = "2405.17549",
    archivePrefix = "arXiv",
    primaryClass = "astro-ph.SR",
    doi = "10.1103/l6qw-8c1h",
    journal = "Phys. Rev. Lett.",
    volume = "135",
    number = "12",
    pages = "125201",
    year = "2025"
}

@article{Orlando:2008uk,
    author = "Orlando, Elena and Strong, Andrew W.",
    title = "{Gamma-ray emission from the solar halo and disk: a study with EGRET data}",
    eprint = "0801.2178",
    archivePrefix = "arXiv",
    primaryClass = "astro-ph",
    doi = "10.1051/0004-6361:20078817",
    journal = "Astron. Astrophys.",
    volume = "480",
    pages = "847",
    year = "2008"
}

@ARTICLE{2024ApJ...973..118P,
       author = {{Puzzoni}, Eleonora and {Fraschetti}, Federico and {K{\'o}ta}, J{\'o}zsef and {Giacalone}, Joe},
        title = "{Role of Magnetic Arcades in Explaining the Puzzle of the Gamma-Ray Emission from the Solar Disk}",
      journal = {\apj},
         year = 2024,
        month = oct,
       volume = {973},
       number = {2},
          eid = {118},
        pages = {118},
          doi = {10.3847/1538-4357/ad65ea},
archivePrefix = {arXiv},
       eprint = {2407.16859},
 primaryClass = {astro-ph.HE},
       adsurl = {https://scixplorer.org/abs/2024ApJ...973..118P}
}

@article{Puzzoni:2025hdk,
    author = "Puzzoni, Eleonora and Fraschetti, Federico and Kota, Jozsef and Giacalone, Joe",
    title = "{Solar Disk Gamma-Ray Emission via Synthetic Magnetic Field from Photosphere to Low Corona}",
    eprint = "2507.15468",
    archivePrefix = "arXiv",
    primaryClass = "astro-ph.HE",
    doi = "10.3847/2041-8213/adf2a6",
    journal = "Astrophys. J. Lett.",
    volume = "989",
    number = "1",
    pages = "L3",
    year = "2025"
}

@ARTICLE{2026ApJ..1002..178D,
       author = {{D{\"o}rner}, Julien and {Effenberger}, Frederic and {Fichtner}, Horst and {Becker Tjus}, Julia and {Jin}, Meng and {Liu}, Wei and {Petrosian}, Vahe'},
        title = "{The Impact of Solar Magnetic Field Configurations on the Production of Gamma Rays at the Solar Disk}",
      journal = {\apj},
         year = 2026,
        month = may,
       volume = {1002},
       number = {2},
          eid = {178},
        pages = {178},
          doi = {10.3847/1538-4357/ae5e5f},
archivePrefix = {arXiv},
       eprint = {2512.01403},
 primaryClass = {astro-ph.HE},
       adsurl = {https://scixplorer.org/abs/2026ApJ..1002..178D}
}

@article{delaTorre:2025llo,
    author = "de la Torre, Pablo and Guti{\'e}rrez, Miguel and Masip, Manuel and Oliver, Alejandro",
    title = "{High-energy Gamma Rays and Neutrinos from the Sun, Jupiter, and Earth}",
    eprint = "2509.20970",
    archivePrefix = "arXiv",
    primaryClass = "astro-ph.HE",
    doi = "10.3847/1538-4357/ae20f0",
    journal = "Astrophys. J.",
    volume = "995",
    number = "2",
    pages = "154",
    year = "2025"
}

@article{Griffith:2024jjy,
    author = "Griffith, Spencer and Beacom, John F. and Li, Jung-Tsung and Peter, Annika H. G.",
    title = "{Angular distribution of gamma rays produced in proton-proton collisions}",
    eprint = "2412.08726",
    archivePrefix = "arXiv",
    primaryClass = "hep-ph",
    doi = "10.1103/yyvx-tnjl",
    journal = "Phys. Rev. D",
    volume = "112",
    number = "4",
    pages = "043009",
    year = "2025"
}

@ARTICLE{2024ApJ...970..131S,
       author = {{Shi}, Guanglu and {Feng}, Li and {Ying}, Beili and {Li}, Shuting and {Gan}, Weiqun},
        title = "{Refinement of Global Coronal and Interplanetary Magnetic Field Extrapolations Constrained by Remote-sensing and In Situ Observations at the Solar Minimum}",
      journal = {\apj},
         year = 2024,
        month = aug,
       volume = {970},
       number = {2},
          eid = {131},
        pages = {131},
          doi = {10.3847/1538-4357/ad5200},
archivePrefix = {arXiv},
       eprint = {2405.18665},
 primaryClass = {astro-ph.SR},
       adsurl = {https://scixplorer.org/abs/2024ApJ...970..131S}
}

@article{CALET:2023nif,
    author = "Adriani, O. and others",
    collaboration = "CALET",
    title = "{Direct Measurement of the Cosmic-Ray Helium Spectrum from 40~GeV to 250~TeV with the Calorimetric Electron Telescope on the International Space Station}",
    eprint = "2304.14699",
    archivePrefix = "arXiv",
    primaryClass = "astro-ph.HE",
    reportNumber = "KEK-TH-2524, KEK-Cosmo-0313",
    doi = "10.1103/PhysRevLett.130.171002",
    journal = "Phys. Rev. Lett.",
    volume = "130",
    number = "17",
    pages = "171002",
    year = "2023"
}

@ARTICLE{2011ApJ...728..122Y,
       author = {{Yoon}, Y.~S. and {Ahn}, H.~S. and {Allison}, P.~S. and {Bagliesi}, M.~G. and {Beatty}, J.~J. and {Bigongiari}, G. and {Boyle}, P.~J. and {Childers}, J.~T. and {Conklin}, N.~B. and {Coutu}, S. and et al.},
        title = "{Cosmic-ray Proton and Helium Spectra from the First CREAM Flight}",
      journal = {\apj},
         year = 2011,
        month = feb,
       volume = {728},
       number = {2},
          eid = {122},
        pages = {122},
          doi = {10.1088/0004-637X/728/2/122},
archivePrefix = {arXiv},
       eprint = {1102.2575},
 primaryClass = {astro-ph.HE},
       adsurl = {https://scixplorer.org/abs/2011ApJ...728..122Y}
}

@ARTICLE{2010ApJ...714L..89A,
       author = {{Ahn}, H.~S. and {Allison}, P. and {Bagliesi}, M.~G. and {Beatty}, J.~J. and {Bigongiari}, G. and {Childers}, J.~T. and {Conklin}, N.~B. and {Coutu}, S. and {DuVernois}, M.~A. and {Ganel}, O. and et al.},
        title = "{Discrepant Hardening Observed in Cosmic-ray Elemental Spectra}",
      journal = {The Astrophysical Journal Letters},
         year = 2010,
        month = may,
       volume = {714},
       number = {1},
        pages = {L89-L93},
          doi = {10.1088/2041-8205/714/1/L89},
archivePrefix = {arXiv},
       eprint = {1004.1123},
 primaryClass = {astro-ph.HE},
       adsurl = {https://scixplorer.org/abs/2010ApJ...714L..89A}
}

@article{Alemanno:2021gpb,
    author = "Alemanno, F. and others",
    title = "{Measurement of the cosmic ray helium energy spectrum from 70 GeV to 80 TeV with the DAMPE space mission}",
    eprint = "2105.09073",
    archivePrefix = "arXiv",
    primaryClass = "astro-ph.HE",
    doi = "10.1103/PhysRevLett.126.201102",
    journal = "Phys. Rev. Lett.",
    volume = "126",
    pages = "201102",
    year = "2021"
}

@article{Linden:2018exo,
    author = "Linden, Tim and Zhou, Bei and Beacom, John F. and Peter, Annika H. G. and Ng, Kenny C. Y. and Tang, Qing-Wen",
    title = "{Evidence for a New Component of High-Energy Solar Gamma-Ray Production}",
    eprint = "1803.05436",
    archivePrefix = "arXiv",
    primaryClass = "astro-ph.HE",
    doi = "10.1103/PhysRevLett.121.131103",
    journal = "Phys. Rev. Lett.",
    volume = "121",
    number = "13",
    pages = "131103",
    year = "2018"
}

@article{Ripperda:2017ujk,
    author = "Ripperda, Bart and Bacchini, Fabio and Teunissen, Jannis and Xia, Chun and Porth, Oliver and Sironi, Lorenzo and Lapenta, Giovanni and Keppens, Rony",
    title = "{A comprehensive comparison of relativistic particle integrators}",
    eprint = "1710.09164",
    archivePrefix = "arXiv",
    primaryClass = "astro-ph.IM",
    doi = "10.3847/1538-4365/aab114",
    journal = "Astrophys. J. Suppl.",
    volume = "235",
    number = "1",
    pages = "21",
    year = "2018"
}

@ARTICLE{1972JOSA...62...55R,
       author = {{Richardson}, William Hadley},
        title = "{Bayesian-Based Iterative Method of Image Restoration}",
      journal = {Journal of the Optical Society of America (1917-1983)},
         year = 1972,
        month = jan,
       volume = {62},
       number = {1},
        pages = {55},
          doi = {10.1364/JOSA.62.000055},
       adsurl = {https://scixplorer.org/abs/1972JOSA...62...55R}
}

@article{Lucy:1974yx,
    author = "Lucy, L. B.",
    title = "{An iterative technique for the rectification of observed distributions}",
    doi = "10.1086/111605",
    journal = "Astron. J.",
    volume = "79",
    pages = "745--754",
    year = "1974"
}


\clearpage
\appendix

\clearpage
\onecolumngrid

\begin{center}
    \Large\bfseries Appendix
\end{center}

\vspace{0.5cm}

Here we provide some additional details that are helpful but not essential for understanding our main results.  First, we show how instrumental angular resolution smearing can be partially undone with deconvolution techniques.  Second, we justify our temporary neglect of the Parker spiral field for the IMF.  Third, we show versions of Fig.~\ref{fig:global_shadow_correlation} for different Carrington rotations.

To investigate how instrumental angular smearing affects the solar shadow morphology, we convolve the intrinsic shadow map with a circular Gaussian point-spread function (PSF), whose standard deviation $\sigma$ is related to the 68\% containment radius by $r_{68}\simeq 1.51\sigma$. We then apply the Richardson-Lucy deconvolution algorithm~\cite{1972JOSA...62...55R, Lucy:1974yx} to attempt to recover the intrinsic shadow morphology. Starting from a uniform initial estimate, the algorithm iteratively updates the reconstructed shadow according to
\begin{equation}
    S_{n+1} = S_n \left[P^{\rm T} * 
    \frac{B}{P * S_n}\right],
    \label{eq:deconvolution}
\end{equation}
where $S_n$ is the reconstructed shadow at iteration $n$, $B$ is the blurred shadow map, $P$ is the PSF, $P^{\rm T}$ is the spatially reversed PSF, and $*$ denotes convolution. The multiplication and division are performed pixel by pixel. We perform 1000 iterations for each angular resolution considered. As this calculation assumes a perfectly known PSF and neglects statistical fluctuations, the results illustrate the potential of deconvolution under idealized observational conditions.

\begin{figure*}[h]
    \includegraphics[width=0.8\textwidth]{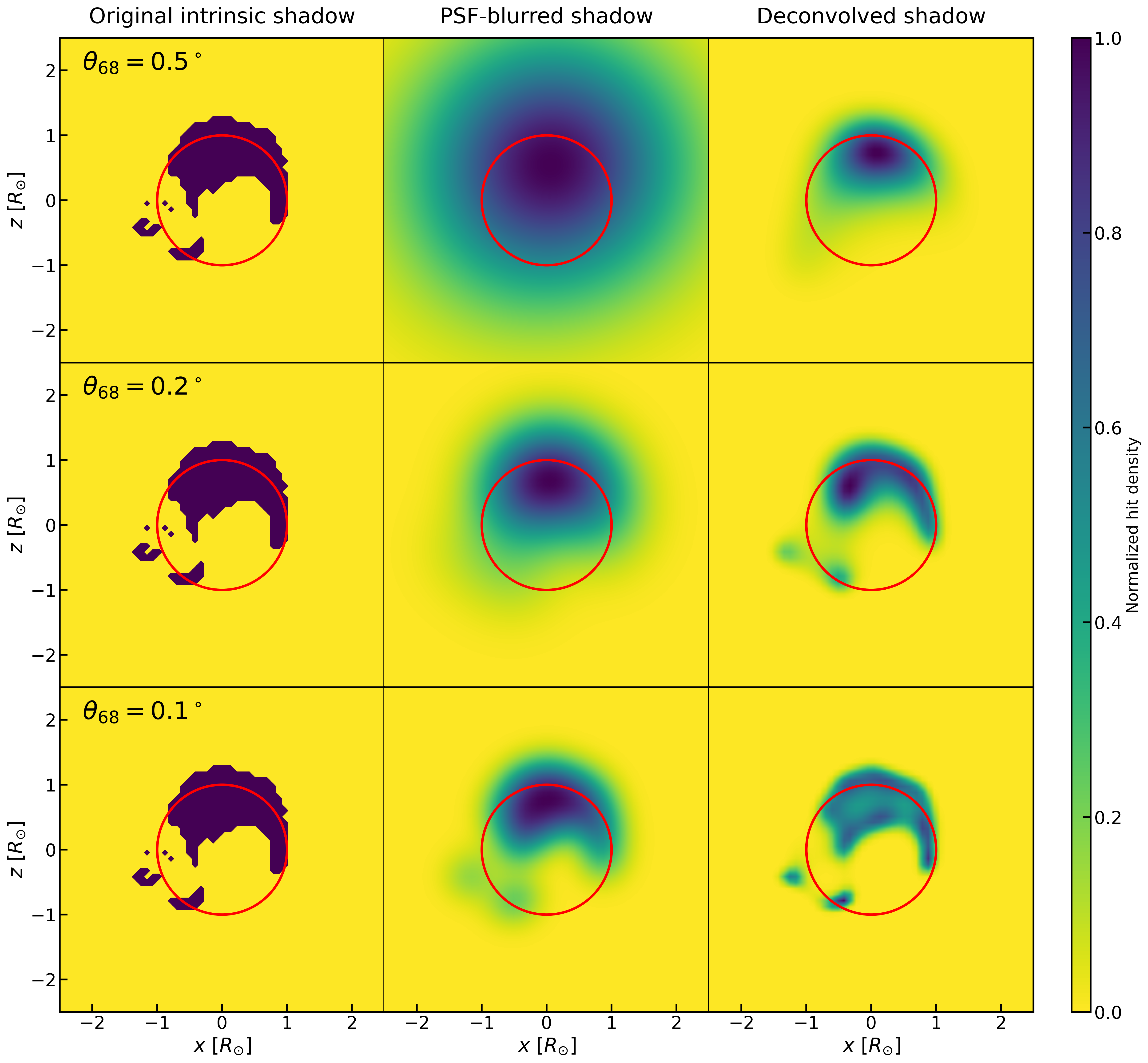}
    \caption{Solar shadow for three instrumental angular resolutions.  \textbf{Left column:} The intrinsic shadow before instrumental blurring. \textbf{Middle column:} The observed shadow obtained by applying simple PSF blurring to the original shadow. \textbf{Right column:} The deconvolved shadow obtained by applying Richardson-Lucy algorithm to the blurred shadow.}
    \label{fig:shadow_deconvolution}
\end{figure*}

\begin{figure}[h]
    \centering
    \includegraphics[width=0.7\textwidth]
    {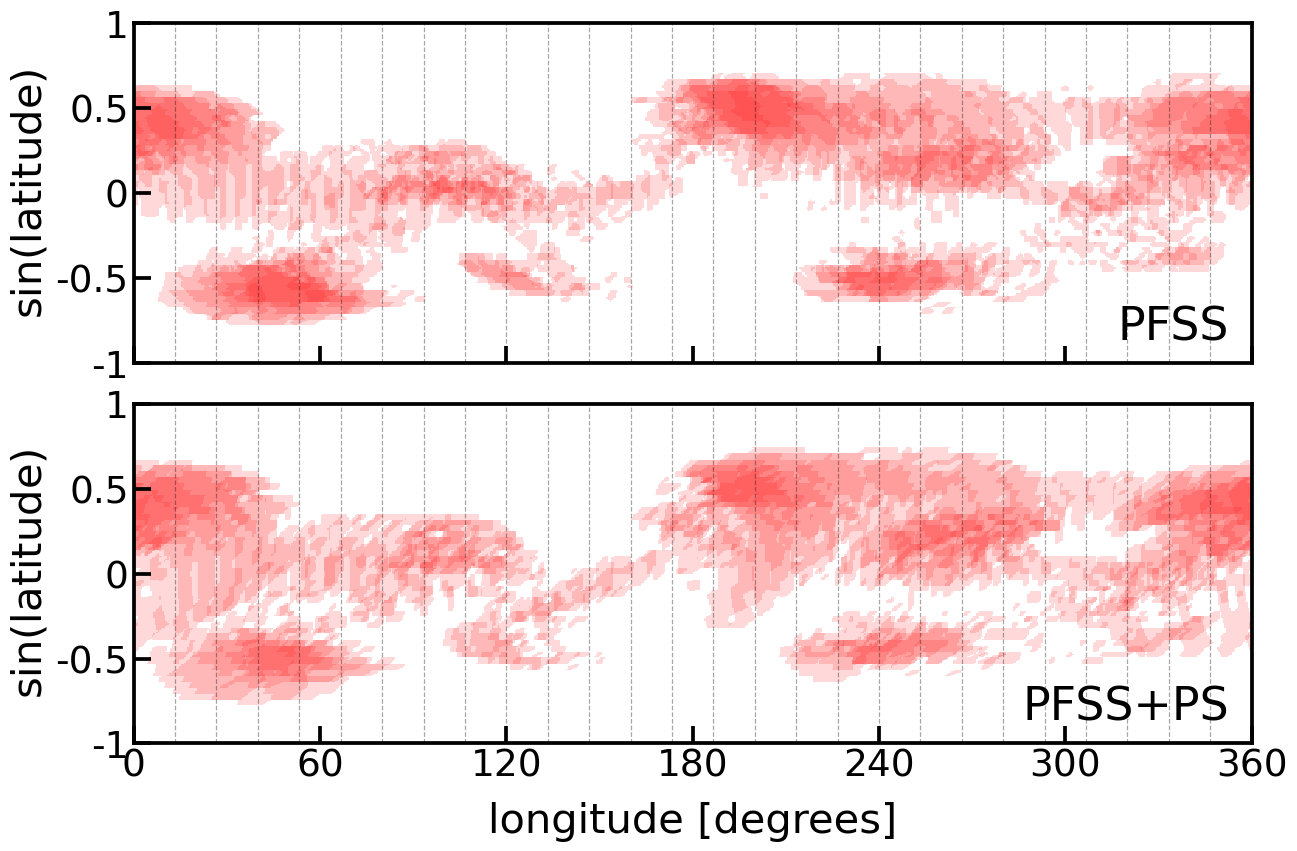}
    \caption{Comparison of the global shadow map (for Carrington rotation 2145) for the PFSS-only case and PFSS + IMF case.  Including the Parker spiral field has only modest effects, mostly slightly shifting regions.  In future work, it can be included in the full calculations.}
    \label{fig:pfss_ps_comparison}
\end{figure}

\begin{figure*}
    \centering
    \includegraphics[width=0.8\textwidth]{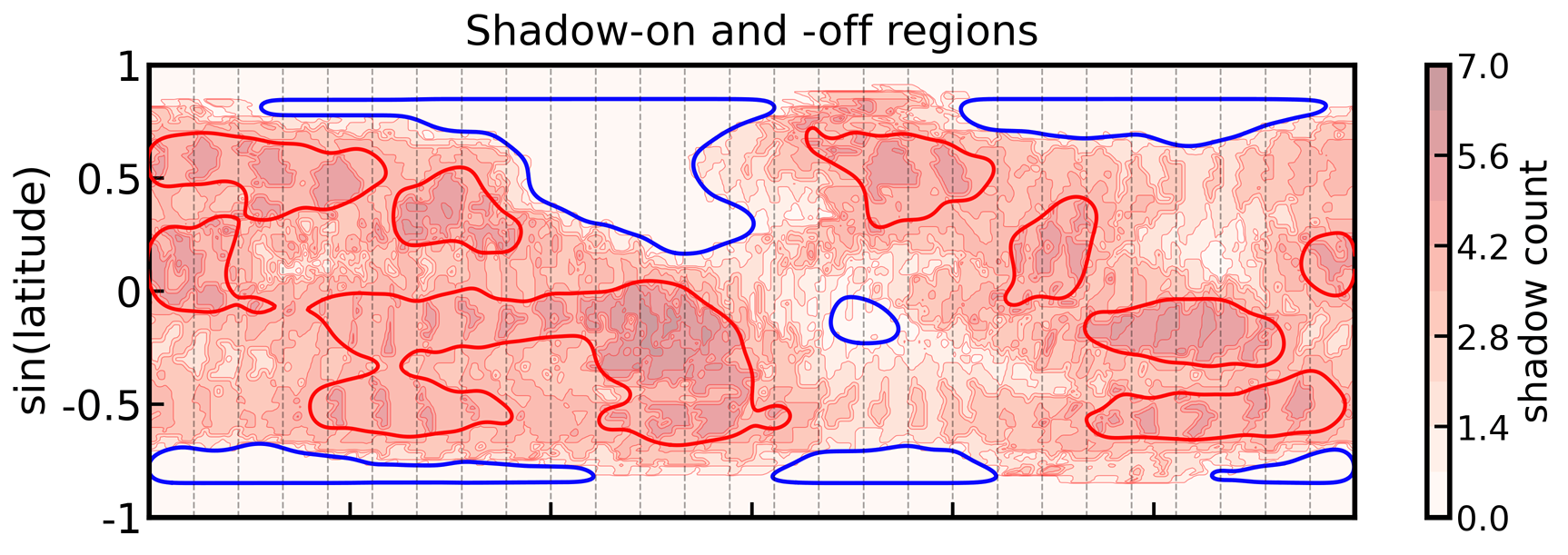}
    \includegraphics[width=0.8\textwidth]
    {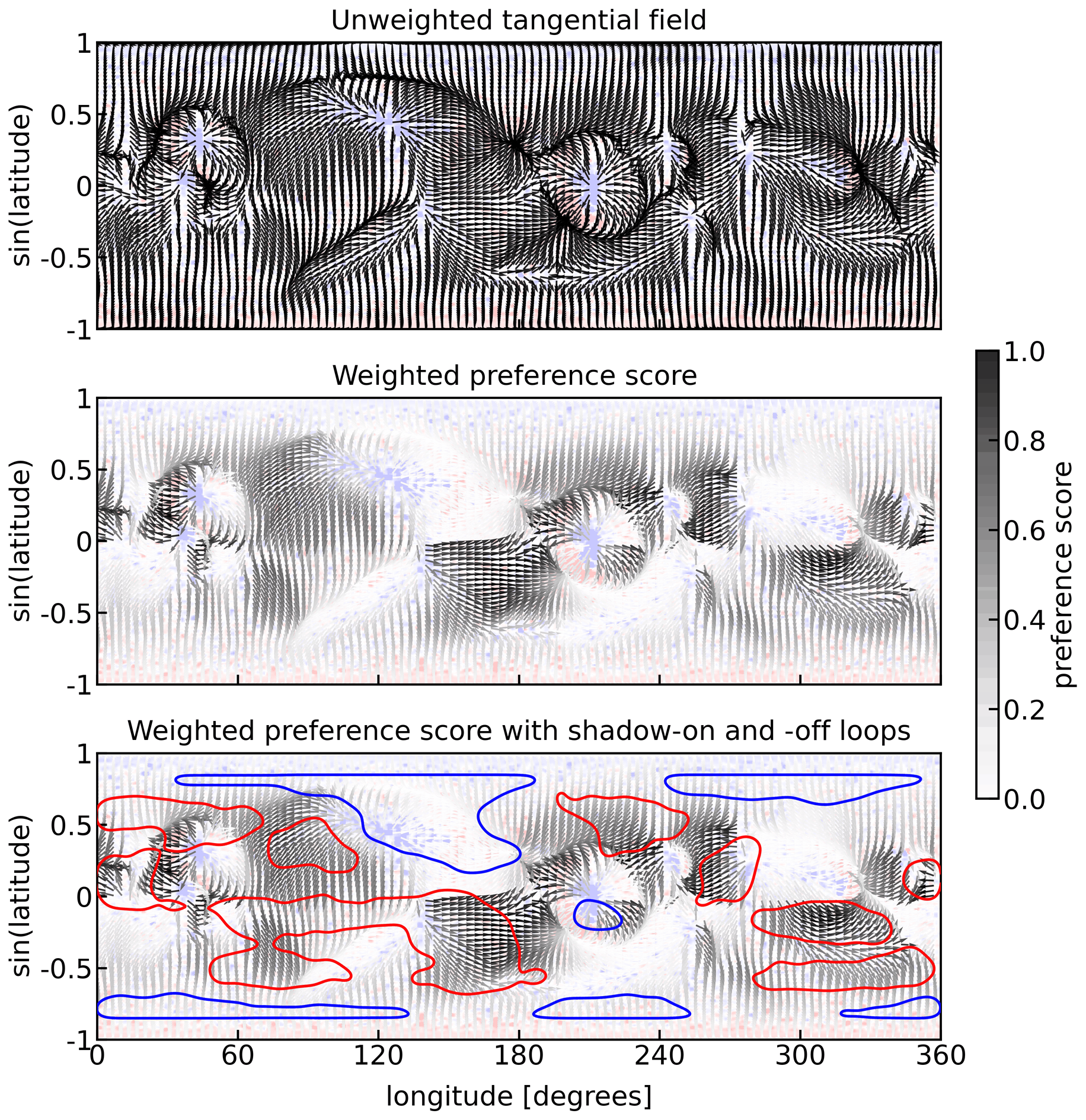}
    \caption{Same as Fig.~\ref{fig:global_shadow_correlation}, but for Carrington rotation 2193, which corresponds to the declining phase of the solar cycle.}
    \label{fig:global_shadow_correlation_2193}
\end{figure*}

\begin{figure*}
    \centering
    \includegraphics[width=0.8\textwidth]{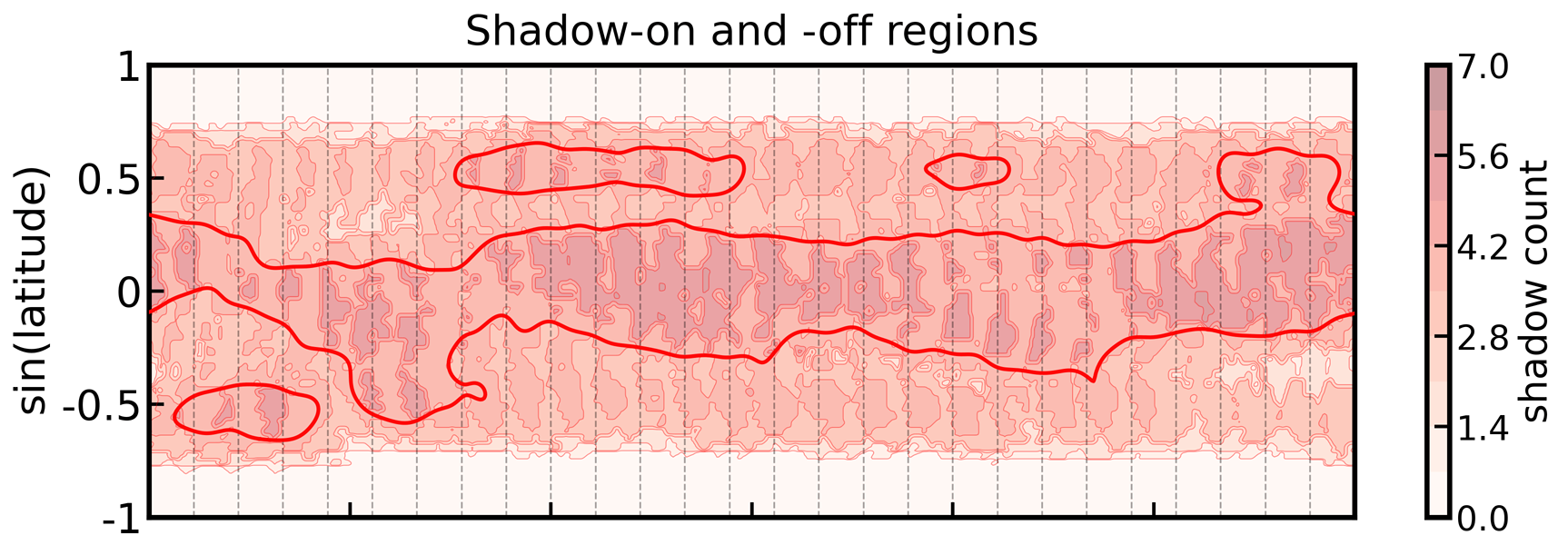}
    \includegraphics[width=0.8\textwidth]
    {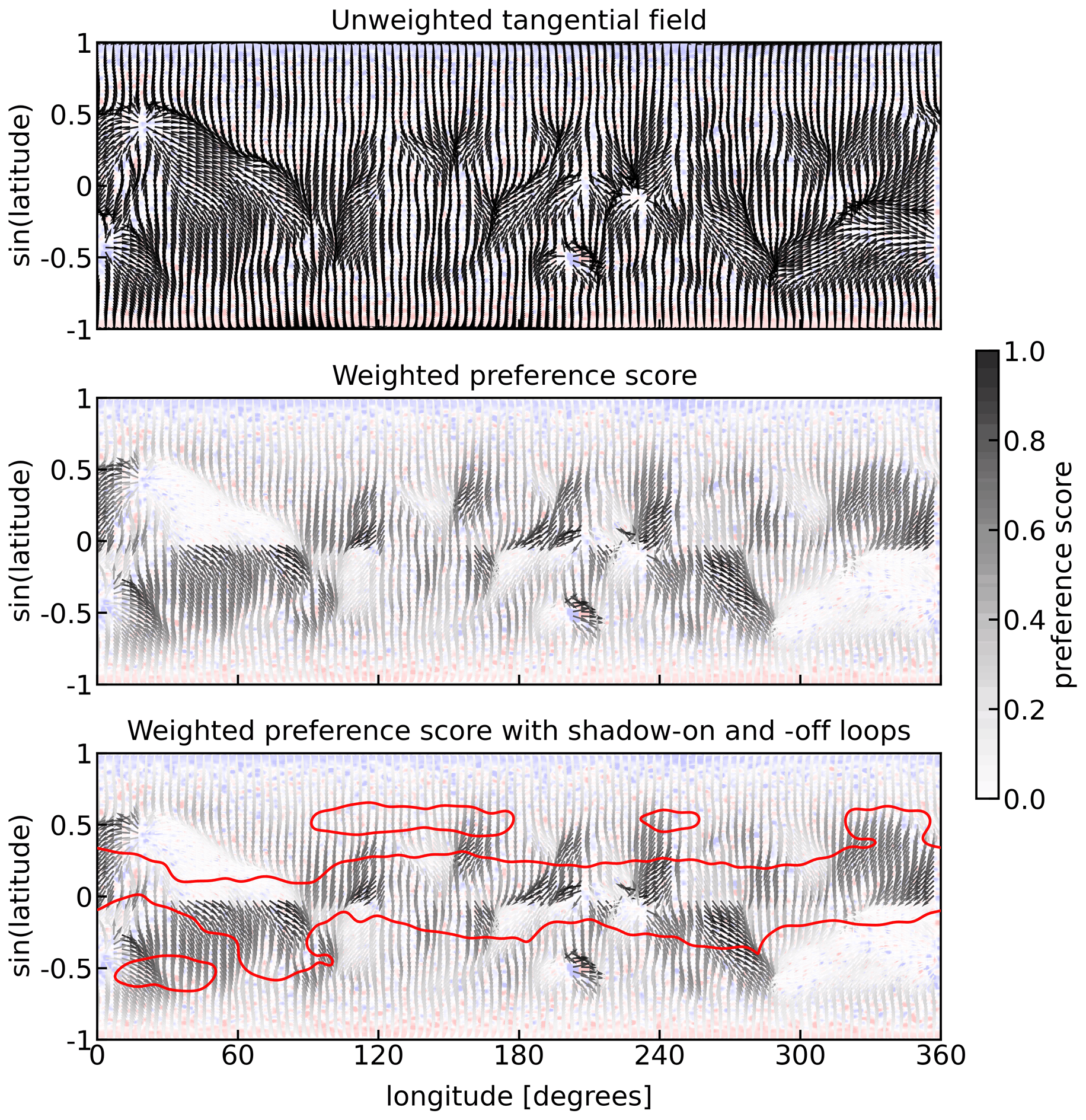}
    \caption{Same as Fig.~\ref{fig:global_shadow_correlation}, but for Carrington rotation 2225, which corresponds to solar minimum.}
    \label{fig:global_shadow_correlation_2225}
\end{figure*}


\end{document}